\documentclass[aps,prx,showpacs,twocolumn,reprint,superscriptaddress]{revtex4-2}
\usepackage{graphicx} 
\usepackage{amsthm}
\usepackage{amsfonts}
\usepackage{amssymb}
\usepackage{physics}
\newtheorem{lemma}{Lemma}
\newtheorem{corollary}{Corollary}
\newtheorem{theorem}{Theorem}
\usepackage{algorithm2e}
\usepackage{hyperref}
\usepackage[capitalise]{cleveref}
\RestyleAlgo{ruled} 
\usepackage[caption=false]{subfig} 
\begin{document}

\title{Real-time scheduling of probabilistic syndrome extraction\\in maximally-modular quantum networks}

\author{Surabhi Luthra}
\thanks{These authors contributed equally to this work}
\email{zcaplut@ucl.ac.uk}
\affiliation{Department of Physics and Astronomy, University College London, London, WC1E 6BT, United Kingdom}

\author{Tenzan Araki}
\thanks{These authors contributed equally to this work}
\email{tenzan.araki@physics.ox.ac.uk}
\affiliation{Department of Physics, Clarendon Laboratory, University of Oxford, Parks Road, Oxford OX1 3PU, United Kingdom}
\affiliation{Mathematical Institute, University of Oxford, Woodstock Road, Oxford OX2 6GG, United Kingdom}

\author{Armands Strikis}
\affiliation{Mathematical Institute, University of Oxford, Woodstock Road, Oxford OX2 6GG, United Kingdom}

\author{Dan E. Browne}
\affiliation{Department of Physics and Astronomy, University College London, London, WC1E 6BT, United Kingdom}

\author{Joseph F. Goodwin}
\affiliation{Department of Physics, Clarendon Laboratory, University of Oxford, Parks Road, Oxford OX1 3PU, United Kingdom}

\begin{abstract}
 Maximally-modular quantum architectures, in which each module hosts a minimal number of physical qubits, are a promising route towards scalable fault-tolerant quantum computation, and naturally provide the non-local connectivity required by high-rate quantum low-density parity-check~(qLDPC) codes. However, inter-module stabiliser measurements mediated by photons rely on probabilistic heralded entanglement generation, complicating the synchronisation of quantum error-correction~(QEC) cycles. To address this, we introduce a multi-level framework for scheduling the syndrome extraction of qLDPC codes in such architectures. At the circuit level, we formulate the partitioning of stabiliser measurements into parallel executable subsets as a strong hypergraph-colouring problem. Within each subset, heralded entanglement-generation trials are parallelised subject to hardware constraints, and successfully generated Bell pairs are fused to perform Shor-style syndrome extraction. We then compare four heuristic strategies for deciding when to switch between subsets, ranging from fixed cut-off times to adaptive rules that use real-time information about previous yields and unsuccessful checks. We evaluate the framework for rotated surface, hyperbolic surface, and bivariate bicycle codes using a circuit-level noise model motivated by trapped-ion architectures based upon cavity-enhanced heralded entanglement generation.
We find that the best strategy depends on how long the local operations used to measure each check take. When these operations are fast, measuring the same check several times within a subset is most strongly associated with higher logical error rates, whereas when they are slow, longer rounds are.
These results inform the co-design of hardware, codes, and schedulers for distributed QEC.
\end{abstract}

\maketitle

\section{Introduction}

Scaling quantum devices while maintaining a high level of coherence is the primary challenge that must be overcome to take full advantage of quantum computation. Quantum error correction (QEC) is the main tool supporting progress towards this goal, and many QEC codes with practically desirable properties have been proposed~\cite{fowler2012surface, bravyi2024high}. To apply these codes in practice, one must also consider how they interact with the hardware, since the performance of QEC is closely related to the scalability of the hardware, the fidelities of the qubits and gates, and the availability of native non-local interactions.

Modularisation is a promising route to scalability, readily enabling the non-local connectivities required by high-rate quantum low-density parity-check (qLDPC) codes~\cite{breuckmann2021quantum} while maintaining high fidelities within each processor. In a modular (or \textit{networked}) quantum device, coherent quantum operations are enabled between multiple quantum processing units (QPUs) of moderate scale~\cite{main2025distributed, gottesman1999demonstrating, monroe2014large}, in contrast to a monolithic device that holds all of its qubits in a single QPU. By transforming the problem of scaling a single QPU to that of reliably and efficiently connecting QPUs, modularity also simplifies each QPU such that its physical qubits may be less susceptible to imperfections, therefore further supporting the effective error suppression provided by QEC. Indeed, distributed QEC has been widely investigated as a promising route towards scalable fault-tolerant architectures~\cite{strikis2023quantum, sutcliffe2025distributed, galimova2026distributed, chandra2025distributed, debone2024thresholds, singh2025modular, singh2026fault, jiang2007distributed, fujii2012distributed, li2012high, nickerson2013topological,nickerson2014freely, gupta2026boundary, shaw2026networked, chandra2026distributed, vaknin2026fault}, and remote syndrome extraction has recently been experimentally demonstrated~\cite{ainley2026error}.

A particularly interesting modular quantum architecture is one where each QPU hosts a minimal number of (around 2 to 5) physical qubits and inter-module interactions are mediated by photons through heralded entanglement generation (HEG) schemes~\cite{monroe2014large}. This is an extreme limit, which we refer to as a \textit{maximally-modular quantum network}. Such an architecture not only minimises engineering complexity per QPU, but also maximises the direct connectivity achievable between data qubits that collectively encode logical qubits. Bipartite entanglement attempts can be made across the network with maximal parallelism, but their probabilistic completion makes the scheduling of non-local checks a critical challenge.
\begin{figure*}[t]
\includegraphics[width=0.98\textwidth]{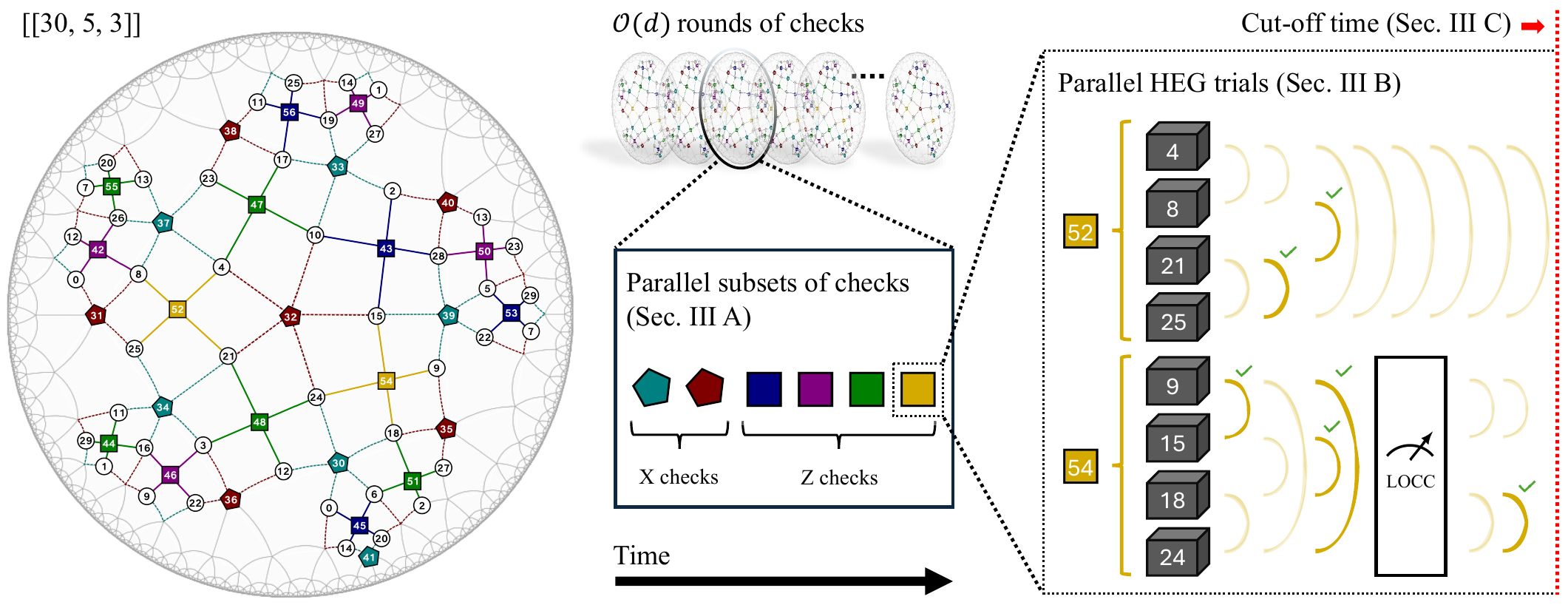}
\caption{Overview of our multi-level distributed QEC scheduling framework for maximally-modular quantum architectures. (left) The [[30, 5, 3]] hyperbolic surface code is shown as an example. Here, data qubits are labelled 0--29, $X$ checks are 30--41 and $Z$ checks are 42--56. In our setting, each data qubit is hosted in a separate module, and weight-$w$ checks are measured by preparing $w$-qubit GHZ states between the corresponding modules. (middle) The different colours of the checks correspond to separate parallel subsets obtained by solving a strong hypergraph-colouring problem introduced in \Cref{subsec:subsets}, and these subsets are measured one after another in each round. (right) Within each subset (shown for the yellow subset as an example), HEG trials are performed in parallel across all checks as described in \Cref{subsec:HEG}. After enough Bell pairs are prepared for a check, local operations and classical communication (LOCC) are applied to fuse them into a GHZ state and complete the check measurement. The ancilla qubits are then re-initialised and the HEG trials resumed to attempt additional repeated checks. Each subset is allocated a generally different cut-off time or other switch condition after which we move on to the next subset, with HEG trials being aborted even if some checks have not been measured successfully (as for check 52 shown in this example). Heuristic strategies with varying levels of adaptability in determining switching between subsets are explored in \Cref{subsec:strategies}.}\label{fig: distributed_QEC}
\end{figure*}

Maximally-modular architectures and their particular application to QEC have been considered for scalable quantum computing for more than two decades~\cite{duan2004scalable}. Early proposals for QEC with few-qubit nodes showed how noisy remote links could be tolerated, in several cases by purifying entangled resource states~\cite{jiang2007distributed,fujii2012distributed,li2012high,nickerson2013topological,nickerson2014freely}. More recent studies of highly distributed surface codes have highlighted the impact of memory decoherence during entanglement generation~\cite{debone2024thresholds} and used fixed cut-off times to limit the wait for probabilistic stabiliser measurements~\cite{singh2025modular,singh2026fault}. Vaknin et al.~\cite{vaknin2026fault} described flagged, post-selected GHZ preparation that suppresses single-qubit errors that propagate onto multiple data qubits, so-called \emph{hook errors}. Related work has explored measuring costly checks less frequently or selecting measurements according to their expected usefulness~\cite{berthusen2024partial,berthusen2025adaptive}.

In this work, we propose a scheduling framework for maximally-modular quantum architectures that spans multiple levels (summarised in \cref{fig: distributed_QEC}), which together parallelise and synchronise the probabilistic check measurements. This includes a circuit-level graph-colouring problem to separate checks into efficiently executable subsets; parallelised HEG trials; and practical strategies to choose cut-off times. In particular, we explore the use of real-time information in choosing cut-off times, which extends the static cut-off times studied in prior work~\cite{singh2025modular,singh2026fault}. As a first step towards establishing practical scheduling strategies, we consider a quantum memory scenario and apply syndrome extraction using bare entangled states without entanglement distillation. The performance of the error-corrected system will be analysed through numerical simulations assuming a set of realistic trapped-ion architectural design choices.

The rest of the article is organised as follows. In \Cref{sec:distributed}, we will first describe networked quantum architectures, focusing on the implementation of distributed QEC. We will then discuss practical considerations in \Cref{sec:practical}, and propose a scheduling framework that optimises resource utilisation. Numerical simulations will be presented in \Cref{sec:numerical}, in which we demonstrate the performance of our framework and compare our syndrome extraction strategies using a realistic error model for a trapped-ion quantum network. We will discuss the results of this work and the future outlook in \Cref{sec:conclusion}.

\section{QEC in networked architectures \label{sec:distributed}}

In a quantum network, \textit{data qubits} are used for the main information storage and are distributed across multiple QPUs, each of which is connected to others via quantum and classical communication channels. These QPUs --- each capable of state preparation, local quantum gates, and measurement --- serve as individual \textit{nodes} or \textit{modules} within the quantum network. Crucially, quantum gates can be implemented between qubits located in separate nodes by consuming pre-shared entangled Bell pairs~\cite{main2025distributed}. In a distributed QEC setting, the logical information is collectively stored in multiple data qubits located in different nodes, and \textit{ancilla qubits} are also typically included in each node to facilitate the extraction of error syndromes. If data qubits in multiple nodes collectively form an error-corrected code block, then a subset of these ancilla qubits may host remotely prepared entangled states so that parities of the data qubits can be measured between separate nodes using local gates and measurements.

Remote entanglement between pairs of nodes can be prepared through various means~\cite{tham2025distributed}, but here we focus on probabilistic heralded entanglement generation (HEG) schemes that utilise interactions between matter qubits and photons at qubit-photon interfaces (QPIs). In each HEG trial, entanglement between a matter qubit and an emitted photonic flying qubit is first created at each of the two nodes, and these two photons are coupled into a photonic network and routed to interfere at a beamsplitter before being detected. The coincident detection of two photons in orthogonal qubit states heralds the success of the HEG trial, and the absence of such an event within the expected arrival window indicates failure. Every time the detector suggests a failed attempt, the same process is repeated, and we do so until a successful detection pattern is observed. While a considerable fraction of failed trials may be due to technical inefficiencies such as the limited photon-collection efficiency achievable with passive optics~\cite{stephenson2020network}, which can be improved, e.g. by utilising optical cavities~\cite{gao2023cavity}, these heralded protocols are fundamentally nondeterministic.

The probabilistic nature of remote entanglement generation suggests that care must be taken when scheduling syndrome extraction across a quantum network. In monolithic devices, the commonly applied ``standard'' syndrome extraction scheme involves only a single ancilla qubit per stabiliser measurement. If the same approach were to be used in a networked architecture, where the ancilla qubit and the data qubits involved in the stabiliser are located in separate nodes of a quantum network, then idling errors may accumulate with a duration that scales linearly with the check weight on average. This is because the remote gate operations would be applied serially in time. The heralding required by each remote gate also implies that this duration is random, so that ensuring synchronous real-time quantum and classical processing would become a challenging task.
 
Alternatively, the local two-qubit controlled Pauli gates used to extract parities can be applied in parallel if the single ancilla qubit of the standard syndrome extraction scheme is fanned out~\cite{haner2021distributed} into a multi-qubit Greenberger–Horne–Zeilinger (GHZ) state that spans the modules in which the data qubits are located. This leads to the circuit applied in Shor-style syndrome extraction~\cite{divincenzo1996fault, nickerson2013topological, nickerson2014freely}. These GHZ states can be prepared directly by generalisations of Bell state HEG schemes~\cite{ainley2024multipartite} if the modules that participate in a check are collectively coupled to a shared optical interface, but state production success rates generally scale unfavourably with the number of participating qubits. An alternative \textit{fusion-based} approach first establishes Bell states between pairs of participating modules, and fuses them together by fixing their parities through local operations and classical communication (LOCC). While the latter method requires at most one additional ancilla qubit and measurement per module, the measurement can be applied in parallel with that required for syndrome extraction, leading to a comparable duration for the required LOCC. If not all data qubits participating in a stabiliser check are located in separate nodes, then the probabilistic remote syndrome extraction only needs to be performed at the boundaries, and the remaining local gates can be applied deterministically. While we focus on the fusion-based scheme in this work, the results apply similarly to direct GHZ state preparation.

Since remote entanglement is probabilistic, the time needed to complete a check is unbounded. To keep syndrome-extraction cycles synchronised, one must therefore choose cut-off times at which the HEG trials of unfinished checks are aborted and the schedule moves on~\cite{singh2025modular, singh2026fault}. This entails a trade-off, since waiting longer allows more checks to succeed, while data qubits idle for longer and each round takes more time. In the standard approach, aborting requires an additional measurement and feedback correction to undo the gates that have already been applied, as described in \cref{app. alternative}. However, if the Shor-style approach is taken, then aborting simply corresponds to stopping HEG trials and resetting ancilla qubits, which is in any case necessary irrespective of whether the checks were successfully measured. To construct a parallelised multi-level framework for distributed QEC, we will focus on Shor-style syndrome extraction in the remainder of this work.

In a maximally-modular architecture, Shor-style syndrome extraction for a weight-$w$ check only requires $w$ modules with one data qubit and two more qubits per module. By preparing a total of $w-1$ Bell states between pairs of modules, they can be fused via LOCC into a GHZ state that spans the $w$ modules (see \cref{fig: ghz_circ} in \cref{sec:GHZ error model} for an example of the fusion circuit with $w=4$). Since checks that share a data qubit cannot be measured simultaneously, the checks are partitioned into subsets that are measured one after another in each round (\cref{fig: distributed_QEC}, middle). The cut-off decision above must therefore be made for each subset in turn. At some point, the HEG trials of the current subset are stopped, ancilla qubits holding unused Bell pairs are reset, and the next subset begins, even if some checks have not yet succeeded. Choosing when to make this switch is the central question of this work. As we will see in \Cref{sec:practical}, the resulting parallel structure enables efficient scheduling of syndrome extractions in practical scenarios.

In \Cref{sec:numerical}, we will apply our scheduling framework to the rotated surface code, hyperbolic surface code and the bivariate bicycle (BB) code for demonstration and analysis. Beyond the fact that they represent a diverse range of codes, their choice is motivated by practical implementation. The rotated surface code~\cite{dennis2002topological,bombin2007optimal} is arguably the most well-understood code in both monolithic and modular architectures. The hyperbolic surface code~\cite{breuckmann2016constructions} and BB code~\cite{bravyi2024high} have appealing encoding rates, but require long-range connectivity, which can be provided by photonic interconnects. Additionally, the rotated surface code and BB code natively support even-weight stabiliser generators, which are more suitable for maximally-modular architectures with a single QPI per module, as we will show in \Cref{sec:practical}. More broadly, the co-design between module and code connectivities combined with tailored scheduling strategies may enable high-rate encodings beyond the reach of single processors.

\section{Scheduling syndrome extraction under probabilistic entanglement\label{sec:practical}}

To schedule syndrome extraction in a distributed quantum architecture is challenging due to the probabilistic nature of HEG. Here, we discuss practical scheduling considerations that span multiple levels of QEC, including a constraint-based scheduling algorithm to parallelise syndrome extraction at the circuit level, and multiple strategies to choose cut-off times for HEG. Our framework is almost entirely applicable to any qLDPC code and more general connectivities beyond maximal modularity. The circuit-level parallelisation algorithm is the only exception as it focuses on using CSS codes in a maximally-modular architecture, but it can be straightforwardly generalised.

\subsection{Circuit-level parallelisation}
\label{subsec:subsets}

We first partition stabiliser checks into subsets that can be measured in parallel, treating $X$ and $Z$ checks separately. In standard syndrome extraction, two-qubit interactions sharing either a data qubit or a check ancilla must occur in different gate layers. This scheduling problem can be expressed as edge colouring of the bipartite Tanner graph~\cite{tremblay2022constant}. In our Shor-style scheme, separate branches of an entangled ancilla resource interact with the data qubits of a check in parallel. We therefore schedule each check as a whole, requiring checks in the same subset to have disjoint data-qubit supports.

The minimum number of such subsets is the strong chromatic number $\chi_S$ of a hypergraph formed from the checks. Since each data qubit then takes part in at most one two-qubit gate per subset, $\chi_S$ is also the minimum depth of the two-qubit gates on the data qubits for Shor-style syndrome extraction. We obtain the partitions with a constraint solver (\cref{app:colouring}), and all partitions used in this work are certified optimal. The solver does not guarantee that the resulting subsets contain equal numbers of checks, which the time-allocation strategies of \cref{subsec:strategies} account for by assigning each subset its own allocation. Since all checks acting on the same data qubit must lie in different subsets, $\chi_S$ is at least the largest number $\Delta$ of checks of one type acting on a single data qubit.

In the rotated surface code, not all data qubits are acted on by an equal number of checks. Data qubits in the bulk of the code block are acted on by two checks of each type, while some boundary qubits have only one check of a given type. Meanwhile, in the BB code, every data qubit is acted on by three checks of each type. We obtain $\chi_S=2$ and $3$, respectively, so both codes saturate the lower bound, giving a two-qubit gate depth of two and three for Shor-style syndrome extraction. Each subset therefore acts on every data qubit in the BB code, and on every bulk data qubit in the rotated surface code, so if a check fails, errors on its data qubits can still be detected by checks in the other subsets. This makes both codes tolerant to occasional missed checks (\cref{app:mech_missed}).

For the hyperbolic surface codes built from the $\{5,4\}$ tiling, in which four pentagonal faces meet at each vertex (in general, an $\{r,s\}$ tiling has $r$-sided faces with $s$ of them meeting at each vertex), every data qubit is also acted on by two checks of each type. However, odd cycles in the tiling or its compactification mean that some check types need three or four subsets (\cref{tab:hyp-5-4-colouring}).

\subsection{Parallel HEG trials \label{subsec:HEG}}
By solving the strong hypergraph-colouring problem for Shor-style syndrome extraction introduced in \Cref{subsec:subsets}, we obtain subsets of stabiliser checks that do not share data qubits and hence can be measured in parallel, given that all GHZ states required in the subset have been prepared. However, the preparation of GHZ states via HEG is a random process that relies on hardware constraints.

In order to maximise the efficiency of GHZ state preparation, we further perform HEG trials in parallel across all checks within each parallelised subset, as illustrated in \cref{fig: distributed_QEC}~(right). The HEG trials are repeatedly performed up to some cut-off time that is either pre-defined or dynamically adjusted as will be discussed in \Cref{subsec:strategies}. In this process, the check is measured via LOCC immediately after enough Bell states are successfully heralded. This LOCC fusion and check measurement takes a fixed duration, which we call the \textit{buffer time} $k_{\mathrm{buffer}}$ and measure in units of HEG trial slots. During the buffer, the modules of that check make no further HEG trials, while the rest of the checks in the same subset may keep repeating their HEG trials. In general, following a successful check measurement, the ancilla qubits are reset and the HEG trials are resumed to potentially measure the check multiple times provided there is sufficient time before the cut-off.

For a fusion-based scheme, the $w$ modules involved in a weight-$w$ check must at least be connected linearly to prepare the $w-1$ Bell states to be fused. Having higher connectivity may lead to significantly increased HEG success probabilities for the same number of trials. For instance, by enabling one additional quantum communication link between the end points of a linearly connected set of modules, we obtain a ring connectivity. If each module contains two QPIs such that all HEG trials can be performed simultaneously, then the additional link provided by the ring connectivity allows each check to try to establish $w$ Bell states at the same time, and consume only the $w-1$ Bell states that were established first. Alternatively, hook errors can be suppressed~\cite{vaknin2026fault} when noise bias can be utilised, by using all $w$ Bell states, at the cost of a generally longer GHZ preparation duration due to flag-based post-selection.

The degree to which a higher connectivity may improve the efficiency also depends on specific hardware constraints, as shown in the following example. Let us consider a practical hardware design, where the nodes of each check are connected in a ring and each node contains only a single QPI. As two HEG trials that share the same node cannot be performed simultaneously, the HEG trials must then be separated into two parallel layers to minimise the temporal overhead. These overlaps only occur within each check, so each parallel layer of all checks can be applied simultaneously, such that only two parallel layers are needed for the entire subset.

For each check, we can execute the two HEG layers sequentially. This means that we repeatedly perform trials for the first layer until a specified success criterion is met, after which we proceed to the second layer and continue until we have prepared all $w-1$ Bell pairs needed to fuse them into a $w$-qubit GHZ state (see \cref{fig: distributed_QEC}, right). Under this parallelisation, each of the two layers contains $\lfloor w/2 \rfloor$ pairs of nodes between which HEG trials take place, and the criterion to end the two layers depends on whether $w$ is odd or even. If $w$ is even, then preparing $\lfloor w/2 \rfloor$ Bell pairs in both layers would imply a preparation of $w$ Bell pairs in total, which is one more than needed, as permitted by a ring connectivity. Therefore, in this case, we may switch to the second layer once the first layer successfully prepares either $m = \lfloor w/2 \rfloor - 1$ or $m = \lfloor w/2 \rfloor$ Bell pairs, and then continue the second layer until the remaining $(w - 1) - m$ Bell pairs are generated. If $w$ is odd, then both layers complete when exactly $\lfloor w/2 \rfloor$ Bell pairs are generated and the ring connectivity does not improve the efficiency.

\begin{figure}[t]
\includegraphics[width=0.48\textwidth]{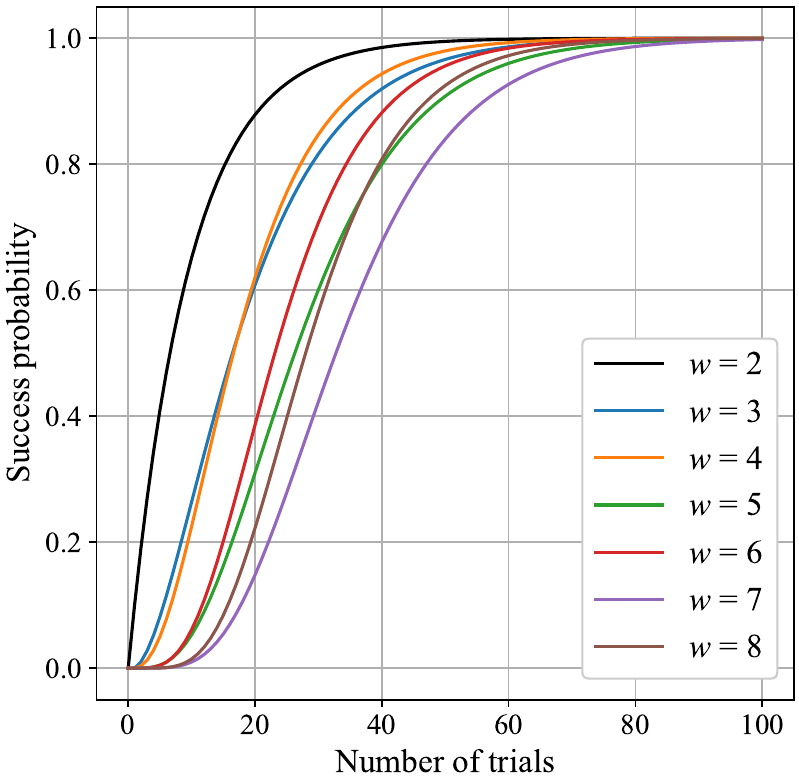}
\caption{Probability of successfully measuring a check of weight $w \in \{2,3,4,5,6,7,8\}$ as a function of the number of entanglement generation trials, including both parallel layers executed sequentially. We consider a ring connectivity with one QPI per module, and assume that a single HEG trial succeeds with probability $p_{\mathrm{trial}} = 0.1$. A successful check measurement can be applied once all $w - 1$ Bell pairs have been successfully generated. Even-weight checks can generally be measured earlier than odd-weight checks. Note that the duration of a check would also include the time it takes for ion shuttling, fusion of Bell states, and the subsequent two-qubit gates and measurements.}\label{fig: check_p}
\end{figure}

Focusing on a single check within a subset, \Cref{fig: check_p} shows the probability of successfully measuring the check as a function of the total number of HEG trials using $w \in \{2,3,4,5,6,7,8\}$ in the above example. Since the local operations used for fusion and the final check measurement are deterministic, the plot corresponds to that of successfully generating the $w-1$ Bell pairs before fusing. As expected, higher-weight checks require more HEG trials to reach some fixed success probability. Due to the ring connectivity, even-weight GHZ states can generally be prepared earlier than odd-weight ones. We refer the reader to \Cref{app. probability} for details, including an analysis of the cumulative distribution of GHZ state preparation and a comparison with alternative approaches.

The above result therefore suggests a possible avenue for software-hardware co-design, where hardware constraints inform us of what code may be particularly suitable for an architecture with a particular connectivity, or vice versa. In the example above with a single QPI per module, our observation suggests that QEC codes with even-weight stabiliser generators, such as the rotated surface code and the BB code, may be particularly well-suited if ring connectivities can be established. Alternatively, there may be regimes in which using slightly larger even-weight checks to measure odd-weight stabilisers proves to be advantageous, and its practical performance would be an interesting future direction to explore.

\subsection{Time-allocation strategies\label{subsec:strategies}}
\begin{figure*}[t]
\includegraphics[width=0.98\textwidth]{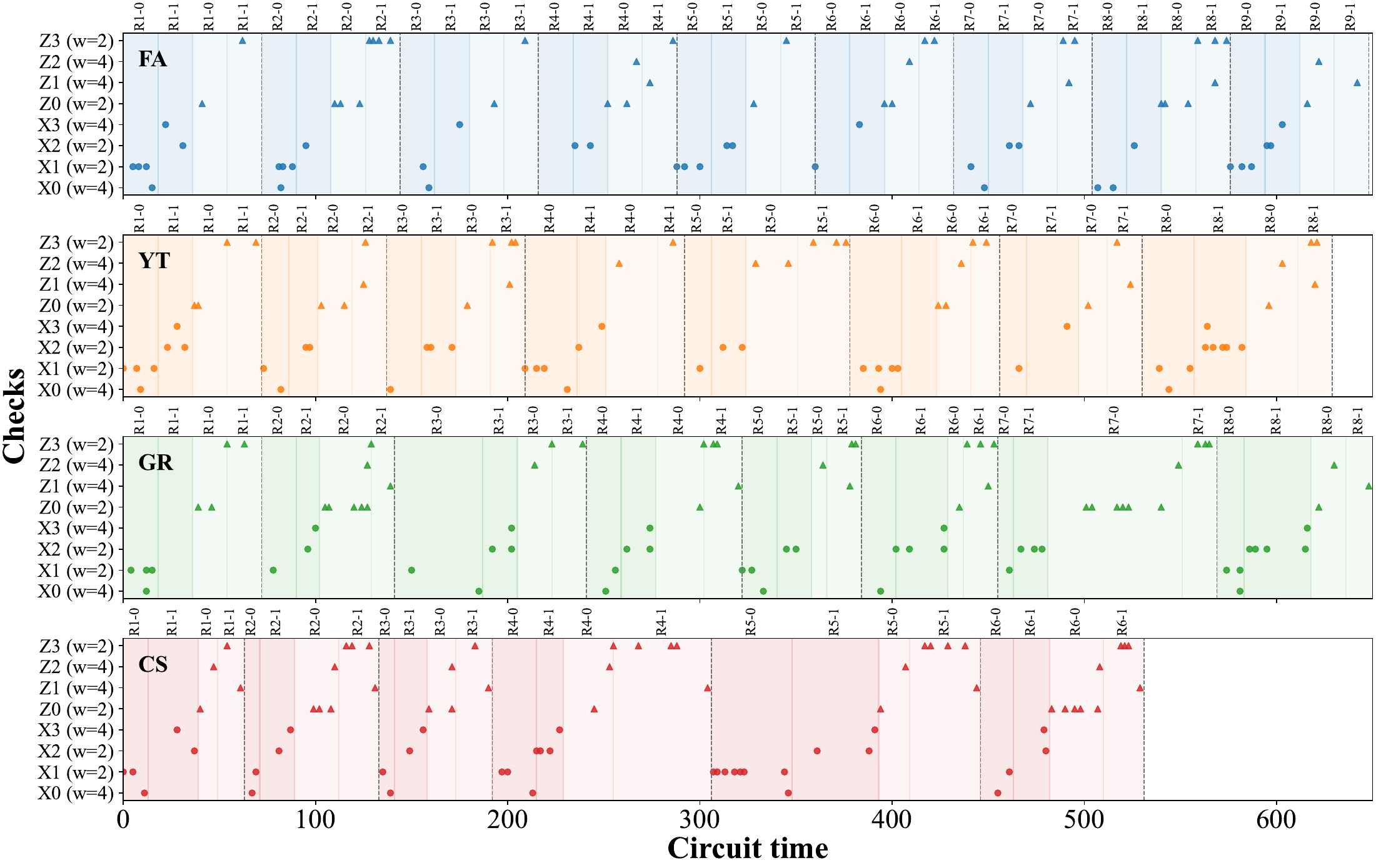}
\caption{A circuit-level schedule instance for the four time-allocation strategies, shown as an example for the distance-3 rotated surface code with $p_{\mathrm{trial}}=0.1$, $\gamma=1$, and
$k_{\mathrm{buffer}}=1$. Each circle (triangle) represents a successful measurement of an $X$ ($Z$) stabiliser check. The vertical coordinate identifies the check, with the check weight $w$ shown in parentheses, while the horizontal coordinate gives the circuit time in units of the duration of each HEG trial. Shaded vertical regions denote the parallel subsets, and the vertical dashed lines represent the boundaries between rounds. Fixed-allocation (FA) repeats the same precomputed subset durations in every round, while the stochastic HEG process produces variable measurement patterns. Yield-tracking (YT) increases a subset's duration when its previous-round yield falls below the target and decreases it when the target is exceeded. Gap-responsive (GR) uses the baseline duration unless one or more checks in the subset obtained no successes in the previous round; in that case, all checks in the subset continue in parallel until every such previously unsuccessful check has succeeded. Complete-subset (CS) continues each subset until all of its checks have succeeded at least once. Note that this shows one stochastic realisation of each schedule; the measurement patterns and durations vary between realisations.}\label{fig: strategies}
\end{figure*}

Parallelising checks and HEG trials makes efficient use of time, but because entanglement generation is probabilistic, the time to complete a check is unbounded and some checks succeed more often than others. Refs.~\cite{singh2025modular,singh2026fault} used fixed cut-off times.
In this work, we consider four strategies for deciding when each parallel subset stops, using different degrees of real-time information. These four strategies are:
\begin{enumerate}
    \item fixed-allocation (FA),
    \item yield-tracking (YT),
    \item gap-responsive (GR), and
    \item complete-subset (CS).
\end{enumerate}
\Cref{fig: strategies} illustrates the four strategies with an example schedule for the distance-3 rotated surface code. As we will see in \cref{sec:numerical}, the error-suppression performance also depends on the buffer time $k_{\mathrm{buffer}}$ introduced in \cref{subsec:HEG}. We consider short, medium and long buffer times of $k_{\mathrm{buffer}}=1$, $14$ and $142$ trial slots, where the short and medium buffer times assume local operations $100$ and $10$ times faster than those of the long buffer time. The durations of the individual operations that make up each buffer time, and how they are converted into trial slots, are given in \cref{app:noise_model}.

\subsubsection{Fixed-allocation (FA)}
In the fixed-allocation (FA) strategy, the allocation for each parallel subset is calculated before the QEC process begins and remains unchanged
throughout the simulation. The allocation may differ between subsets because checks in different subsets can vary in quantity and weight.

For a subset $S$ containing $n_S$ checks, we choose the smallest allocation $k_S$ for which the expected number of successful check measurements reaches a target proportional to the subset size,
\begin{equation}
    \sum_{i\in S} \mathbb{E}[N_i(k_S)]
    \geq \gamma n_S,
    \label{eq:fa_allocation}
\end{equation}
where $\gamma > 0$ is the target check success rate and $\mathbb{E}[N_i(k)]$ is the expected number of successful measurements of check $i$ during an allocation of duration $k$ (see \cref{app:expected_measurement_yield}). For example, $\gamma = 1$ corresponds to one expected successful measurement per check on average, and $\gamma > 1$ to more. The same precomputed allocation is used for every round, independently of the outcomes observed in previous rounds.
The target $\gamma$ therefore controls the trade-off described in \cref{sec:distributed} through the allocation $k_S$. A larger $\gamma$ gives each subset more time, so that more checks can complete their Bell pairs before the subset ends. Since partially prepared resources are otherwise discarded, a longer allocation wastes less entanglement and leaves fewer checks missed, so fewer rounds are needed overall. A smaller $\gamma$ instead shortens each round, so the data qubits accumulate less idling noise between successive measurements of their checks.

\subsubsection{Yield-tracking (YT)} 
The yield-tracking (YT) strategy uses the FA allocations as a baseline but
updates the allocation of each subset between rounds according to how many checks were successful in the previous round, so that the yield tracks the target. While there are various ways to implement such a strategy, in the following we will describe our specific implementation.

The cut-off time allocated for each subset $S$ in the first round, $k_S^{(1)}$, corresponds to that in FA. Let $N_S^{(r)}$ denote the total number of successful measurements obtained in subset $S$ during round $r$. This includes repeated successful measurements of checks that have already succeeded in that round. The observed yield per check is therefore
\begin{equation}
    f_S^{(r)} = \frac{N_S^{(r)}}{n_S}.
\end{equation}

The target-to-observed-yield ratio is defined as
\begin{equation}
    q_S^{(r)}
    =
    \operatorname{clip}\left(
        \frac{\gamma}{f_S^{(r)}},
        \frac{1}{2},2
    \right),
\end{equation}
where the ratio is set to $2$ when $f_S^{(r)}=0$, and $\operatorname{clip}(x,1/2,2)$ restricts its argument to the interval $[1/2,2]$. The allocation used in the following round is then
\begin{equation}
    k_S^{(r+1)}
    =
    \max\left\{
        \bigg{\lfloor}
            k_S^{(1)}
            \left[
                1+\eta\left(q_S^{(r)}-1\right)
            \right]
        \bigg{\rceil},\,
        k_{\mathrm{buffer}}+1
    \right\},
\end{equation}
where $\eta$ is the adjustment strength chosen to be $0.5$ unless otherwise stated, $k_{\mathrm{buffer}}+1$ is the minimum valid allocation, and $\lfloor x\rceil$ denotes rounding $x$ to the nearest integer. Please refer to \cref{app:ya_strength} for simulations of this strategy under other $\eta$ values.

A subset that produces fewer successes than targeted consequently receives a longer allocation in the following round, whereas a subset that
overachieves receives a shorter allocation. The correction is applied to the FA allocation rather than to the previous round's allocation, so allocations cannot drift away from the baseline over many rounds. The clipping bounds the ratio to a factor of two in either direction, and the damping by $\eta$ further limits the change, so that a single unusually successful or unsuccessful round cannot produce an excessively large change in the subsequent allocation. Note that, because the damping is applied linearly, the response is not symmetric. For $\eta=0.5$, an allocation can increase by up to $50\%$ but decrease by only up to $25\%$, which biases the strategy towards extending subsets whose checks fall short of the target. Other choices, such as a multiplicative update $k_S^{(r+1)}=k_S^{(1)}\big(q_S^{(r)}\big)^{\eta}$ that treats under- and over-yield symmetrically, are possible, and we leave their comparison to future work.

\subsubsection{Gap-responsive (GR)} 
The gap-responsive (GR) strategy responds to individual checks rather than only to the aggregate subset yield. The first round uses the FA
allocations. At the beginning of each subsequent round, we identify checks that produced no successful measurement in the immediately preceding round.

If no check in a subset failed completely, that subset uses its baseline FA allocation. If one or more checks in the subset failed completely, those
checks become priority checks. The subset is then allowed to run until all priority checks have obtained at least one successful measurement. The other checks in the same subset run under this same stopping time and may therefore obtain repeated successes.

Once all priority checks have succeeded, the subset terminates immediately and the schedule proceeds to the next subset, even if the baseline FA allocation has not been reached. GR therefore responds to gaps in the syndrome record, that is, to checks that failed completely, while keeping the whole subset running in parallel.

\subsubsection{Complete-subset (CS)} 
The complete-subset (CS) strategy does not use a precomputed allocation. Each parallel subset runs until every check in that subset has obtained at least one successful measurement. The duration of the subset is therefore set by the slowest first success among its checks.

Checks that succeed before the slowest check are not stopped. They may continue attempting HEG and can produce repeated successful measurements while the remaining checks are being completed. CS therefore guarantees that every check succeeds at least once per round, but the duration of a round has no upper bound.

\section{Numerical simulations \label{sec:numerical}}
To demonstrate our QEC scheduling framework and compare the above strategies, we consider instances from three code families: the rotated surface code, the hyperbolic surface code, and the bivariate bicycle (BB) code. For each code in \cref{tab:codes}, we incorporate the components of the scheduling framework presented in \cref{sec:practical} into a circuit-level QEC memory simulation. We first describe the noise model and schedule metrics, then compare the strategies across hardware regimes and target check success rates. 

\begin{table}[t]
    \centering
    \renewcommand{\arraystretch}{2}
    \setlength{\tabcolsep}{0.5em}
    \begin{tabular}{c|ccc|c}\toprule
    \textbf{Code Family} & $\boldsymbol{n}$ & $\boldsymbol{k}$ & $\boldsymbol{d}$ & \textbf{Ref.} \\
    \hline
    Rotated Surface Code & 121 & 1 & 11 & \cite{dennis2002topological,bombin2007optimal}\\
    Hyperbolic Surface Code & 360 & 38 & 8 & \cite{breuckmann2016constructions, breuckmann2017hyperbolic}\\
    Bivariate Bicycle (BB) Code & 144 & 12 & 12 & \cite{bravyi2024high}\\
            \botrule
    \end{tabular}
    \caption{Example qLDPC codes simulated in this work.}
    \label{tab:codes}
\end{table}

\subsection{Setup and noise model}
\label{subsec:noise_model}

We simulate a circuit-level Pauli noise model for a maximally-modular
trapped-ion network. The physical error parameter $p$ denotes the
error probability assigned to a successfully prepared remote Bell
pair. The probabilities of local faults are specified relative to
$p$, as summarised in \cref{tab:noise model}. Motivated by designs with cavity-enhanced photon collection~\cite{schupp2021interface}, we consider
heralded Bell-pair generation probabilities
$p_{\mathrm{trial}}=0.1$ and $p_{\mathrm{trial}}=0.05$ in the comparison across hardware
regimes. The scans over the target check success rate use $p_{\mathrm{trial}}=0.1$.

Successful Bell pairs are fused into the GHZ ancillas used for
Shor-style syndrome extraction. We propagate Bell-pair, fusion-gate,
and ancilla-readout faults into an effective Pauli error model for
these ancillas (see \cref{sec:GHZ error model}). Data and ancilla
qubits also accumulate dephasing while idle. Consequently, a strategy
affects the noisy circuit through both the timing of successful check
measurements and the waiting time between them. Further details of
the hardware assumptions, effective GHZ errors, and operation
durations are given in \cref{app:noise_model}.

\subsection{Schedule metrics}
\label{subsec:statistical_metrics}

For each parameter choice, we generate $1000$ independent stochastic schedules. All corresponding noisy circuits are sampled for $1000$ shots each, except the BB-code results at $p=4 \times 10^{-3}$, which use $100$ shots per circuit to reduce the decoding cost, as the higher logical error rate still gives sufficient failure counts.

Let $N$ be the number of stabiliser checks and $n_i$ the number of successful measurements of check $i$ over a full schedule. To compare strategies with the same measurement budget, we terminate each schedule after the first completed round for which $N^{-1}\sum_{i=1}^{N}n_i\geq 3d$, where $d$ is the code distance, so that each check is measured approximately $3d$ times on average.

We report the combined logical-error estimate
\begin{equation}
L=\frac{\min(1,\widehat P_X+\widehat P_Z)}{3d},
\end{equation}
where $\widehat P_X$ and $\widehat P_Z$ are the separately
estimated whole-circuit block-failure probabilities.
We divide by the stopping target $3d$ rather than by the actual number of rounds to compare the different strategies, with different numbers of rounds, over the decoding block defined by the same stopping criterion.

The logical error rate indicates which strategy performs best, but does not reveal why. We therefore also characterise each schedule with a range of metrics that describe how long the circuit runs and how its measurements are distributed, namely the total circuit duration $T$, the duration per round $D$, the temporal irregularity $I$ of the intervals between successive measurements of each check, and the normalised Jain fairness $F$ of the measurement counts across checks. These metrics are studied to help explain differences in logical performance between strategies, and to help predict the performance of schedules prior to running full circuit-level simulations.

\paragraph{Circuit duration and duration per round.}
If $\tau_{r,s}$ is the duration of subset $s$ in round $r$, including
HEG trials and LOCC measurement buffers, and $R$ is the number of
completed rounds, we report the total circuit duration and the duration per round,
\begin{equation}
    T=\left\langle\sum_{r=1}^{R}\sum_s\tau_{r,s}\right\rangle,
    \qquad
    D=\frac{T}{\langle R\rangle},
\end{equation}
where the averages are over stochastic schedules. $T$ is the time taken to reach the stopping target. $D$ is the average duration of a round and therefore indicates how long idling errors can accumulate. Since the stopping rule fixes the average number of measurements per check rather than the number of rounds, $T=D\langle R\rangle$ also depends on how many rounds a strategy needs. A strategy with short rounds can therefore accumulate more idling noise overall if it needs many of them. Repeated measurements of a check within a subset count towards this target and so reduce the number of rounds, whereas checks that are not measured successfully in a round increase it (\cref{app:round_counts,app:mech_repeats}).

\paragraph{Temporal irregularity.}
The coefficient of variation is commonly used to characterise the
variability of inter-event times~\cite{goh2008burstiness}. Here, we
apply it to the spacing of repeated measurements of each check.
Let $t_{i,j}$ be the circuit-global time of the $j$th successful
measurement of check $i$, and define consecutive gaps
$\Delta t_{i,j}=t_{i,j+1}-t_{i,j}$. For a check with $n_i\geq3$
successes, we calculate
\begin{align}
\begin{split}
    I_i &=
    \frac{1}{\overline{\Delta t}_i}
    \sqrt{\frac{1}{n_i-2}
    \sum_{j=1}^{n_i-1}
    \left(\Delta t_{i,j}-\overline{\Delta t}_i\right)^2},\\
    \overline{\Delta t}_i &=
    \frac{1}{n_i-1}\sum_{j=1}^{n_i-1}\Delta t_{i,j}.
\end{split}
\end{align}
The schedule's temporal irregularity $I$ is the mean of $I_i$ over
eligible checks with a positive mean gap. $I$ quantifies how uneven the intervals between successive measurements of a check are. It vanishes for evenly spaced measurements and increases when bursts of measurements are separated by long pauses. Evenly spaced but long intervals therefore still give $I = 0$. Because $I$ is a ratio of time intervals, it is unchanged when all times are rescaled. It therefore describes the pattern of measurement spacing rather than its length, which $D$ and $T$ capture.

\paragraph{Normalised Jain fairness.}
We adapt Jain's fairness index~\cite{jain1984fairness} to measure how
evenly total successes are distributed across checks. For nonzero
total yield and $N>1$, we rescale its range $[1/N,1]$ to $[0,1]$ as
\begin{equation}
    F=
    \frac{
        \displaystyle
        \frac{\left(\sum_{i=1}^{N}n_i\right)^2}
             {N\sum_{i=1}^{N}n_i^2}
        -\frac{1}{N}
    }{
        1-\frac{1}{N}
    }.
\end{equation}
Checks with no successes are included with $n_i=0$. Then $F=1$
indicates equal measurement counts, while $F=0$ is the limiting case
in which all successes belong to one check. $F$ quantifies how evenly measurements are distributed across checks, whereas $I$ quantifies how evenly they are distributed in time.

Note that $T$, $I$ and $F$ are calculated once per schedule before averaging over the schedules, and $D$ follows from $T$ and the mean number of rounds. Their uncertainties therefore reflect variation between schedules rather than shot noise.

\subsection{Performance across codes and hardware regimes}
\label{subsec:simulated_results}

\begin{figure*}[p]
    \centering
    \includegraphics[width=\textwidth,height=0.83\textheight,keepaspectratio]
        {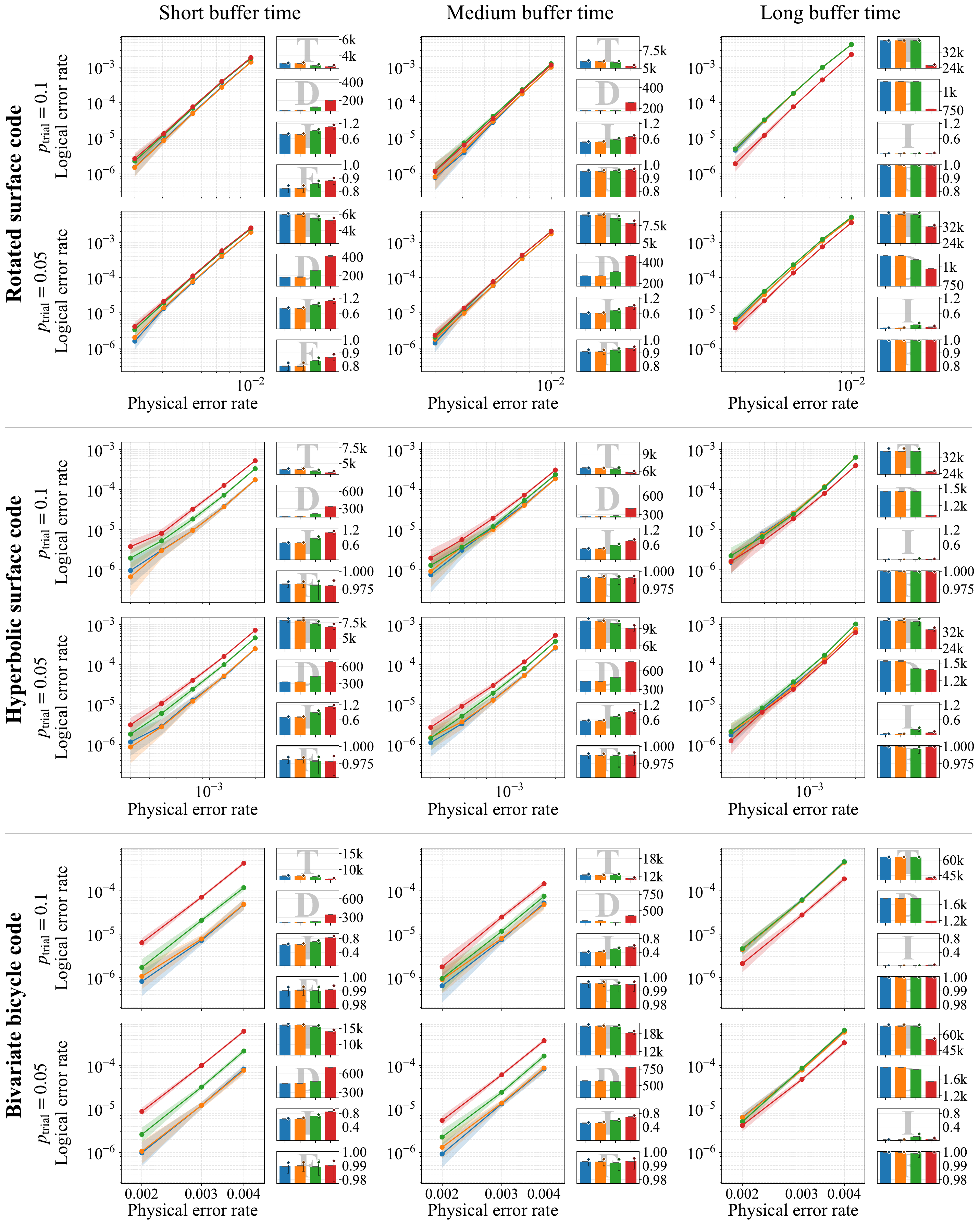}
    \caption{Performance of the fixed-allocation (FA, blue), yield-tracking (YT, orange), gap-responsive (GR, green), and complete-subset (CS, red) strategies for the rotated surface,
hyperbolic surface, and BB codes. Paired rows show
$p_{\mathrm{trial}}=0.1$ and $0.05$ for each code; columns show short,
medium, and long LOCC measurement buffers.
FA, YT, and GR use $\gamma=1$.
Each block shows the combined logical error rate
$\min(1,\widehat P_X+\widehat P_Z)/(3d)$ as a function of the physical error rate $p$, where
$\widehat P_X$ and $\widehat P_Z$ are separately estimated
whole-circuit block-failure probabilities and $d$ is the code
distance. The accompanying metrics are, from top to bottom, total circuit
duration ($T$), duration per round ($D$), temporal irregularity
($I$), and normalised Jain fairness ($F$). Colours indicate the strategy. Logical-error axes share a vertical scale within
each code, but not between codes; $T$ and $D$ axes are scaled separately
between buffer regimes. Logical-error shading shows the
likelihood-based uncertainty described in
\cref{app:simulation_methods}. Metric bars show means with
approximate $95\%$ confidence intervals; for $T$, $I$ and $F$, offset
whiskers show observed extrema and diamonds mark the $99$th
percentile.}
    \label{fig:multicode_buffer_p_trial}
\end{figure*}

We compare the four time-allocation strategies for the three codes
in \cref{tab:codes}, varying the LOCC measurement buffer and
$p_{\mathrm{trial}}$ while fixing $\gamma=1$ for FA, YT, and GR, with the results shown in \cref{fig:multicode_buffer_p_trial}.
CS does not use this parameter. We compare strategies
within each code, since the codes differ in their parameters
and logical structures. We find that no strategy performs best in every regime. 

FA and YT perform almost identically for all three codes, mostly within the uncertainty bands, indicating that the yield feedback in YT offers little benefit at $\gamma = 1$. With short and medium buffers, they generally give the lowest logical-error estimates, although some differences are small, particularly for the rotated surface code. CS performs worse with these buffers, particularly for the hyperbolic and BB codes. With long buffers, by contrast, it gives the lowest logical error rates for all three codes. For example, at $p_{\mathrm{trial}}=0.1$ and $p=3\times10^{-3}$, the BB-code logical error rate for CS is approximately ten times that of FA with a short buffer, but approximately $2.2$ times lower with a long buffer. Using real-time information therefore improves logical performance only in some regimes. Moving on as soon as every check has succeeded helps CS with long buffers, but the repeated measurements this allows are costly with short and medium buffers.

The duration per round $D$ helps to explain this reversal. CS generally has longer rounds with short and medium buffers, but shorter rounds with long buffers, where it can move on once every check has completed rather than waiting for a precomputed allocation to expire, as the other strategies must. However, $D$ alone does not determine the performance of the full memory experiment, because the number of rounds also depends on the strategy. In particular, repeated successes allow CS to reach the average-$3d$ stopping target in fewer rounds (\cref{fig: strategies}, \cref{app:mech_repeats}). Its logical-error estimate therefore reflects both the timing within rounds and how many rounds are performed. The total duration $T$ combines both effects, but it does not determine the ordering by itself either. CS has the shortest total duration in every case in \cref{fig:multicode_buffer_p_trial}, yet it performs worst with short and medium buffers, where its repeated measurements are costly. This may be explained by when the measurements occur. While waiting for the slowest check, CS measures other checks several times within the same subset, after which these checks wait until the next round. 

The temporal irregularity provides further insight.
GR often has larger $I$ where its logical performance is worse
than FA and YT, while repeated measurements in CS can produce
clusters of successes separated by longer intervals between
subset visits. Conversely, low irregularity does not ensure
good performance if measurements are regularly but widely spaced.
The fairness $F$ remains close to unity in most cases, so all four strategies distribute measurements nearly evenly across checks, and $F$ does not explain the ordering. The differences between strategies in these regimes therefore arise mainly from the timing of measurements rather than from how evenly they are distributed across checks. For the BB code, we quantify these observations in \cref{app:mech_age}. With short and medium buffers, the temporal irregularity and the fraction of repeated measurements are most strongly correlated with the logical error rate, whereas with long buffers the duration per round is.

Reducing $p_{\mathrm{trial}}$ from $0.1$ to $0.05$ generally worsens
logical performance and increases duration per round. Overall, the best strategy depends on the hardware, which determines how waiting for checks to succeed should be balanced against moving on and revisiting the subset later. The following scans examine how
this trade-off changes when the target check success rate is varied.

\begin{figure}[tbp]
    \centering
    \includegraphics[width=0.98\columnwidth]
        {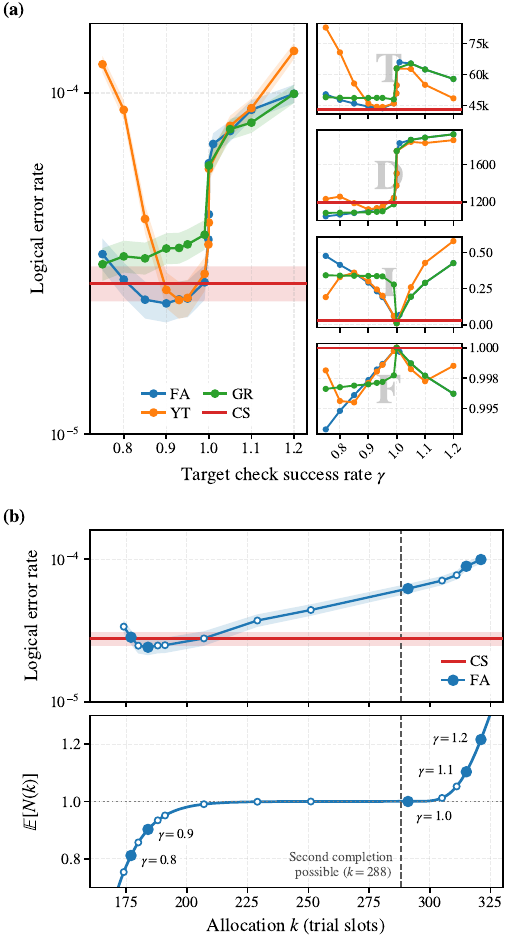}
\caption{Sensitivity to the target check success rate for the
$[[144,12,12]]$ BB code with a long measurement buffer and
$p_{\mathrm{trial}}=0.1$.
(a) Logical-error estimates and schedule metrics at
$p=3\times10^{-3}$. The logical-error estimate is the
capped sum of the separately estimated $X$- and $Z$-basis
block-failure probabilities divided by $3d$. The metrics are, from top
to bottom, total circuit duration ($T$), duration per round ($D$),
temporal irregularity ($I$), and normalised Jain fairness ($F$). The
strategies are fixed-allocation (FA), yield-tracking (YT),
gap-responsive (GR), and complete-subset (CS); CS is independent of
$\gamma$. Additional targets near $\gamma=1$ were simulated for FA and
YT. Shading shows the uncertainties described in
\cref{app:simulation_methods}.
(b) Top: FA logical-error estimate at $p=3\times10^{-3}$ as a function
of its allocation $k_S$, with CS shown for reference. Bottom: expected
number of completed measurements per weight-$6$ check under FA,
$\mathbb{E}[N(k)]$, as a function of the allocation $k$, including
measurement buffers. In both parts, filled markers indicate the
smallest allocations that meet the labelled targets, and open markers
those of the additional FA targets. The vertical dashed line marks the
earliest possible second completion.}
    \label{fig:bb_gamma_scan}
\end{figure}

\subsection{Sensitivity to the target check success rate}
\label{subsec:bb_gamma}

The main grid compares FA, YT, and GR at a common target of
$\gamma=1$. To test how sensitive that comparison is to the target,
we vary $\gamma$ between $0.75$ and $1.2$ for the $[[144,12,12]]$
BB code with a long measurement buffer, with additional targets near $\gamma=1$ for FA and YT
(\cref{fig:bb_gamma_scan}). CS does not depend on $\gamma$ and therefore serves as a reference. Although FA and YT give similar
logical-error estimates in the main grid, they differ markedly
at $\gamma=0.8$ in this scan (\cref{app:mech_missed,app:mech_gamma}). At this target, YT's rounds are only about $20\%$ longer than those of FA, but because it misses more checks it needs about $56$ rather than $45$ rounds, so its total duration is about $50\%$ longer. At $\gamma=0.9$, FA and YT are competitive with CS, while GR is worse. Increasing the target to $\gamma=1$ raises their logical error rates, making
CS clearly preferable in this comparison. The ordering observed at $\gamma=1$ therefore does not hold for all values of $\gamma$.

The expected yield for FA in \cref{fig:bb_gamma_scan}(b), given by \cref{eq:expected_yield}, explains the sharp change near $\gamma=1$. Since every check in this BB code has weight $6$, \cref{eq:fa_allocation} reduces to $\mathbb{E}[N(k_S)]\geq\gamma$, so each marker is the smallest allocation at which this curve reaches $\gamma$. Once the allocation is long
enough for most checks to succeed once, the expected number of
completed measurements per check is close to one. It nevertheless
remains below one until repeat measurements become possible:
at any finite allocation, some checks still have no successful
measurement. A second completion requires a fresh HEG process
and a second measurement buffer, so it is possible only after $2(2+k_{\mathrm{buffer}})=288$ trial slots, with $k_{\mathrm{buffer}}=142$ for the long buffer (dashed line), and the expected yield stays nearly flat until then. As a result, raising
$\gamma$ from $0.9$ to $1$ increases the FA allocation from
$184$ to $291$ trial slots, even though the target check success rate changes
only modestly. Across this plateau, the FA logical error rate rises overall with the allocation (\cref{fig:bb_gamma_scan}(b), top), whereas for $\gamma$
between about $0.85$ and $0.95$, where FA performs best, it is flat
within the uncertainty. With short and medium buffers, second completions become possible before most checks have completed once, so there is no such plateau. YT and GR inherit the FA allocation as their
baseline, although their realised durations also depend on
the observed outcomes.

Consistent with this picture, all three strategies have longer
rounds at $\gamma=1$ than at $\gamma=0.9$ and, although they need fewer rounds, a longer total duration. Their measurements
also become more regular and their counts more evenly
distributed, yet their logical performance worsens. With a long buffer, aiming for a higher yield can therefore be counterproductive, since the additional time increases idling noise without providing much more syndrome information.

\subsection{Wide-range tuning of the target check success rate}
\label{subsec:target_rate_tuning}

\begin{figure}[tbp]
    \centering
    \includegraphics[width=\columnwidth]
        {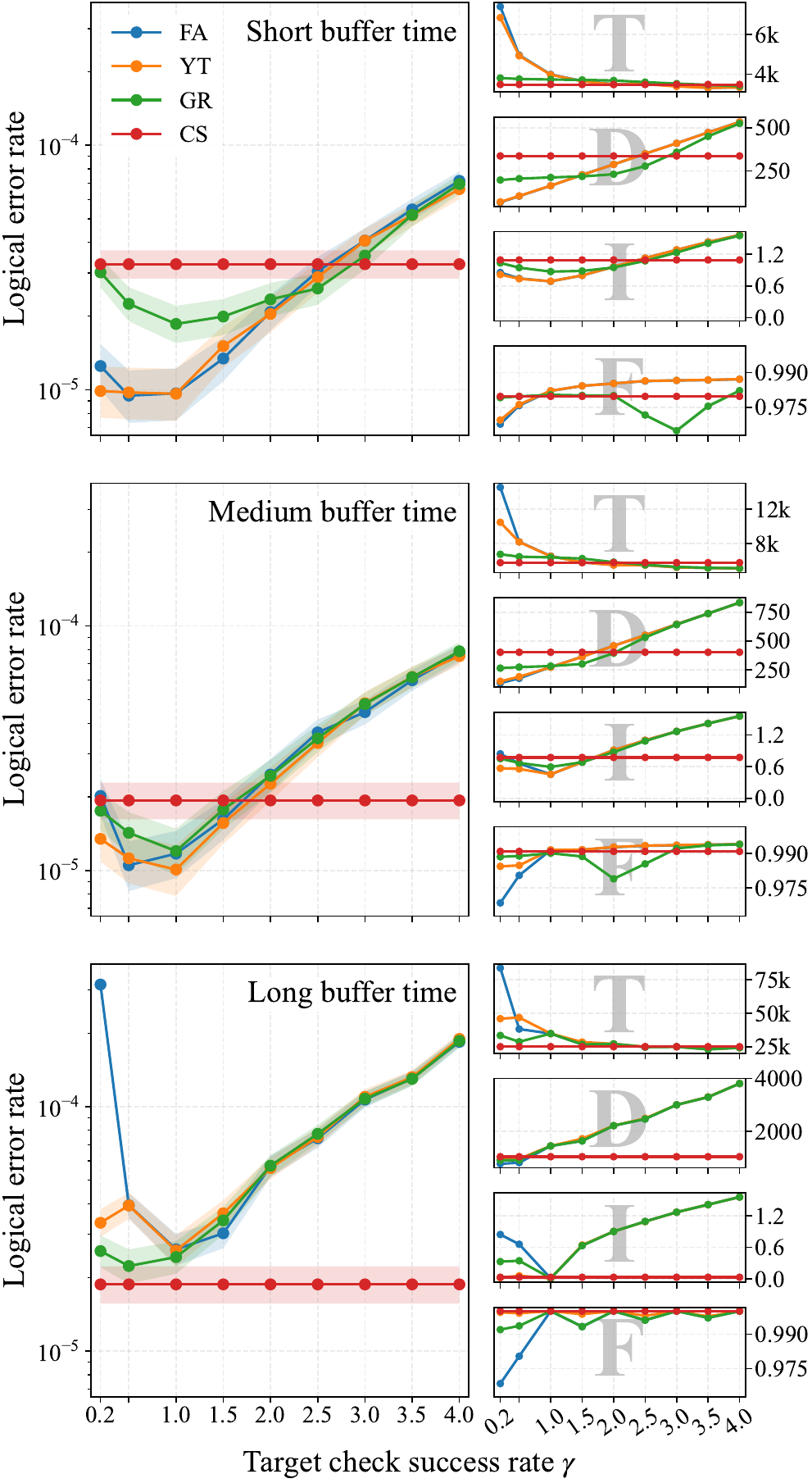}
    \caption{Wide scan of the target check success rate for the distance-8 hyperbolic
    surface code at $p_{\mathrm{trial}}=0.1$ and
    $p=7.75\times10^{-4}$. Rows show short, medium, and long
    buffers. The left panels show the capped sum of the separately
    estimated $X$- and $Z$-basis block-failure probabilities,
    divided by the fixed target $3d$. The right panels show, from top to bottom, total circuit duration ($T$),
    duration per round ($D$), temporal irregularity ($I$), and
    normalised Jain fairness ($F$). The strategies are fixed-allocation (FA), yield-tracking (YT), gap-responsive (GR), and complete-subset (CS); CS is independent of $\gamma$.}
    \label{fig:hyp_wide_gamma}
\end{figure}

The long-buffer BB example shows that a small change in $\gamma$ near unity can substantially change both the allocation and logical performance. We now examine whether the best strategy changes over a wider range of $\gamma$ and for different buffer times. For this, we consider the distance-8 hyperbolic surface code and scan $\gamma$ from $0.2$ to $4$ at fixed $p_{\mathrm{trial}}=0.1$ and $p=7.75\times10^{-4}$ (\cref{fig:hyp_wide_gamma}).

With short and medium buffers, FA and YT remain close for $\gamma\geq0.5$. Reducing $\gamma$ below $1$ gives no clear improvement, and at $\gamma=0.2$ GR and, with the medium buffer, FA become worse. At $\gamma=0.5$, each round is shorter, but approximately twice as many rounds are needed to reach the stopping target, so the total duration is longer. The wider scan also reveals a crossover. FA and YT outperform CS near $\gamma = 1$ but fall behind it at large $\gamma$. GR approaches FA and YT as the target increases.

With a long buffer, CS has the lowest central logical-error estimate at every sampled target, though the uncertainty bands overlap in some low-target comparisons. FA and YT give lower error estimates at $\gamma=1$ than at $0.5$, even though their rounds are longer at $\gamma=1$; because they need half as many rounds, their total duration is shorter. At $\gamma=0.2$, the FA logical error rate increases by about an order of magnitude, whereas YT and GR remain close to their values at $\gamma=0.5$. FA then has the shortest rounds of any strategy, but it needs about $108$ rounds, compared with $49$ for YT and $37$ for GR, so its total duration is almost twice that of YT. Its temporal irregularity also rises sharply. At large $\gamma$, FA, YT and GR perform similarly. Their rounds become longer and their measurements more irregular, while their total duration decreases slightly because fewer rounds are needed, and the measurement counts remain nearly equal across checks. Neither the duration per round nor the total duration alone therefore identifies a good value of $\gamma$. At low targets, many short rounds lengthen the total duration, whereas at high targets, fewer but longer rounds increase the idling within each round and the irregularity of the measurements. The logical performance reflects a competition between the number of rounds, their duration, and the regularity of the intervals between measurements.

\section{Conclusion \label{sec:conclusion}}
We have developed a multi-level scheduling framework for quantum error
correction in maximally-modular networks, where probabilistic heralded entanglement generation (HEG) can make
syndrome extraction slow and unpredictable. The framework partitions
stabiliser checks into parallel subsets, performs HEG trials concurrently
within each subset, and determines when to advance to the next subset.
Using quantum-memory simulations of rotated surface, hyperbolic surface,
and bivariate bicycle (BB) codes, we compared four time-allocation strategies: fixed-allocation, yield-tracking, gap-responsive, and complete-subset. The strategies differ in circuit duration and in when and how often each check is measured, so a schedule must be evaluated together with the noise and operation times of the hardware.

Across all three codes, no time-allocation strategy consistently gave the
lowest logical error rate. At the baseline target check success rate $\gamma=1$, for which each subset is allocated enough time for one expected successful measurement per check,
the fixed-allocation and yield-tracking strategies performed similarly and
generally the best with short and medium measurement buffers,
whereas the complete-subset strategy was favoured with long buffers. This ordering can change with $\gamma$. In the long-buffer BB scan, for example, reducing $\gamma$ from $1$ to $0.9$ made the fixed-allocation and yield-tracking strategies competitive with the complete-subset strategy.
The schedule metric that best predicted the logical error rate depended on the buffer time. With short and medium buffers, it was the amount of repeated measurement, reflected in the temporal irregularity, whereas with long buffers it was the duration per round, together with the total circuit duration at low targets, where shorter rounds require many more rounds to reach the stopping target. Nearly equal measurement
counts can also conceal irregular spacing. Moreover, suppressing repeated
measurements in the complete-subset strategy improved logical performance with
short and medium buffers in the hyperbolic and BB code simulations (\cref{fig:hyp_ma_repetitions,fig:bb_repeats}),
despite leaving the duration per round nearly unchanged. We leave to future work whether stopping each check after its first success in a subset also benefits the allocation-based strategies. These results show that the timing of syndrome information is an important consideration in distributed QEC.

While we focus on a single code block in this work, the framework can be applied in more general scenarios by allowing each parallel subset to span multiple code blocks. We also separated the $X$ and $Z$ checks for circuit-level parallelisation, but an interleaved approach would also be interesting to explore, especially when considering how interleaved $X$ and $Z$ checks interact with hook errors and whether repeated measurements then carry new syndrome information (\cref{app:mech_repeats}).

A natural next step is to consider other degrees of modularity, where each module may host multiple data and ancilla qubits. The
circuit-level parallelisation can be extended by redefining which checks
compete for data qubits, local operations, or optical links within a
module; the associated HEG and measurement times would then need to be
re-evaluated. It would also be valuable to test how the hook-error-suppressing GHZ preparation scheme of Ref.~\cite{vaknin2026fault}, including its additional preparation overhead, performs under different time-allocation strategies. Finally, in this work, we have considered error-corrected quantum memories rather than logical computation. Operations such as lattice surgery likewise rely on repeated stabiliser measurements and may benefit from similar scheduling, although their merge--split protocol and logical-parity readout require a separate
fault-tolerance analysis.

\section*{Data Availability Statement}
The datasets generated and analysed during the current study are available in the Zenodo repository, \url{https://doi.org/10.5281/zenodo.25471023}~\cite{dataset}.

\section*{Acknowledgments}
TA thanks B\'{a}lint Koczor, Lorenzo Versini, and Shinichi Sunami, and SL thanks George Umbrarescu, for helpful discussions.

Numerical simulations utilise Stim~\cite{gidney2021stim} and decoding is performed using PyMatching~\cite{higgott2025sparse} for rotated surface codes and hyperbolic surface codes, and BP--OSD from the LDPC library~\cite{roffe2022ldpc, roffe2020decoding} for bivariate bicycle codes. Hyperbolic surface codes based on the construction in Ref.~\cite{breuckmann2016constructions} were generated using the CSSLO package~\cite{websterCSSLO, webster2023}. Quantum circuits are illustrated using the Quantikz LaTeX package~\cite{kay2026tutorial}.

TA acknowledges support from the Oxford-Uehiro Graduate Scholarship Programme. TA acknowledges the use of the University of Oxford Advanced Research Computing (ARC) facility~\cite{richards2015university} in carrying out this work. TA further acknowledges the HPC provisions funded by the UKRI Future Leaders Fellowship award Theory to Enable Practical Quantum Advantage (MR/Y015843/1).
SL is supported by the Engineering and Physical Sciences Research Council (EPSRC) [grant number EP/S021582/1]. SL acknowledges the use of the UCL Kathleen High Performance Computing Facility (Kathleen@UCL), and associated support services, in the completion of this work. 
AS thanks UKRI for the Future Leaders Fellowship Theory to Enable Practical Quantum Advantage [MR/Y015843/1].
JG acknowledges EPSRC funding under the Horizon Europe Guarantee [EP/Y026438/1] for the European Research Council (ERC) selected and approved ERC Starting Grant MICRON-QC [101077098].

For the purpose of Open Access, the authors have applied a CC BY public copyright licence to any Author Accepted Manuscript version arising from this submission.

OpenAI Codex (GPT-6.1 Sol) and Anthropic Claude (Opus 5.5) were used to assist with writing and debugging portions of the code and to help draft and revise parts of the manuscript. The authors reviewed and edited the relevant material and take responsibility for the code, the results, and the final text.

\clearpage

\appendix

\section{Alternative error-corrected modular architectures and syndrome extraction \label{app. alternative}}
While we focus on maximally-modular architectures with Shor-style syndrome extraction in this work, our results are relevant to alternative design choices. Here, we will describe a few different choices and discuss their relation to our work.

\begin{figure}[t]
\includegraphics[width=0.48\textwidth]{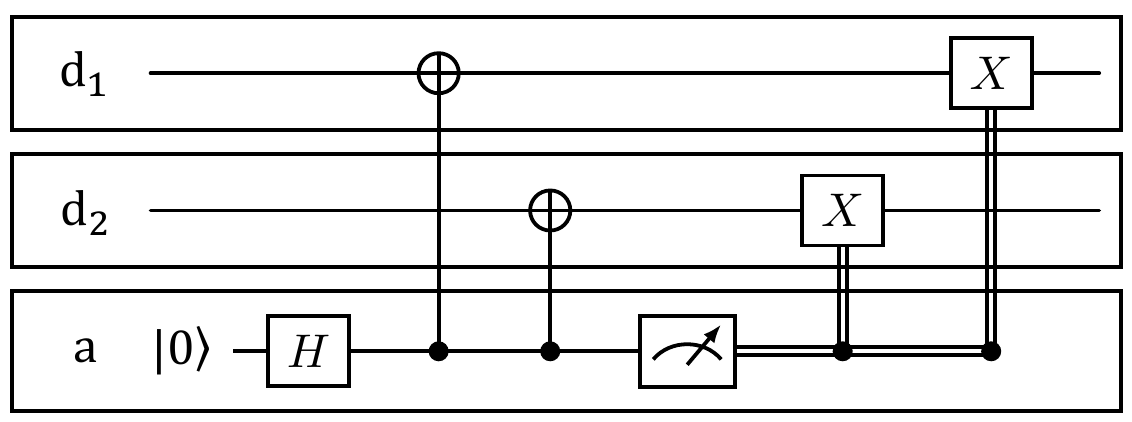}
\caption{To abort checks when standard syndrome extraction is applied on a maximally-modular device, one can measure the ancilla in the $Z$ rather than $X$ basis, and apply a correction depending on the measurement outcome. While the correction is valid when noiseless, a single fault can lead to correlated data errors if we abort before all the remote gates are applied for a check. The example here shows a weight-2 $X$ check, and this generalises straightforwardly to higher-weight checks and different Pauli stabilisers.}\label{fig: abort_nonFT}
\end{figure}

An alternative to Shor-style syndrome extraction is to apply the standard syndrome extraction circuit across modules, which can take two approaches in a maximally-modular architecture: either allowing each node to have a data qubit, ancilla qubit, and network qubit, or introducing additional nodes designated to hold ancilla qubits such that each node only contains either a data or ancilla qubit, paired with a network qubit. In the former approach, a weight-$w$ syndrome measurement would involve a local two-qubit interaction between the data and ancilla qubit in one node and $w-1$ remote two-qubit gates mediated by the network qubits. In the latter approach, all two-qubit gates between data and ancilla qubits are remotely operated using network qubits, such that $w$ remote operations are required. Given a limited number of QPIs per module, these approaches apply remote gates serially with depths that scale linearly with the check weight, as opposed to constant depths in Shor-style syndrome extraction. Checks can similarly be aborted, e.g. based on cut-off times, in the standard syndrome extraction circuit by undoing the effects of intermediate gate operations as shown in \cref{fig: abort_nonFT}. However, single faults on the ancilla qubit can lead to correlated data-qubit errors.

The standard syndrome extraction circuit can also be straightforwardly applied beyond maximal modularity for checks that span different modules. In this scenario, however, one may also prepare a GHZ state between the modules participating in the check and use standard syndrome extraction fully locally. This hybrid approach between Shor-style and standard syndrome extraction is what the results of our work directly generalise to, where the probabilistic preparation of remote GHZ states can be scheduled according to our multi-level scheduling framework, and the deterministic local gates for standard syndrome extraction would simply correspond to an increased LOCC measurement buffer $k_{\mathrm{buffer}}$. To generalise our strong hypergraph-colouring problem to consider these more general degrees of modularity would be a particularly interesting future direction.

Remote syndrome extraction may be utilised even in modular architectures where each module fully contains one or more code blocks, e.g. for lattice surgery. A hybrid Shor-standard approach may similarly be employed in this case by adapting the results of this work.

\section{Partitioning checks into parallel subsets}
\label{app:colouring}

Here we give the constraint formulation used to partition the checks of each type into parallel subsets. As described in \cref{subsec:subsets}, checks in the same subset must have disjoint data-qubit supports.

This can be framed as a colouring problem on a hypergraph $H=(V,E)$ obtained from the Tanner graph of one check type, whose vertices $V$ are the checks and whose hyperedges $E_q=\{i:q\in S_i\}$ contain all checks acting on data qubit $q$, where $S_i$ denotes the support of check $i$. Assigning each check $i$ a subset label, or colour, $c_i$, every check in a hyperedge must receive a distinct colour,
\begin{equation}
    c_i\neq c_j
    \qquad\text{whenever}\qquad
    S_i\cap S_j\neq\varnothing.
    \label{eq:strong_colouring}
\end{equation}

This is a \emph{strong colouring} of $H$, and the minimum number of parallelisable subsets is its strong chromatic number $\chi_S(H)$. Equivalently, the strong colouring is a vertex colouring of a \emph{check-conflict graph}, whose vertices represent checks and whose edges connect overlapping checks. 

We use the CP-SAT solver from OR-Tools~\cite{ortools,cpsatlp} to minimise the number of subsets (\cref{algo:1}). Since relabelling the colours gives an equivalent partition, we fix one check's colour to reduce this symmetry. A solution is certified minimum only when the solver reports \texttt{OPTIMAL}; a \texttt{FEASIBLE} result supplies a valid partition without certifying minimality. 

\begin{algorithm}[t]
\caption{Partitioning checks into parallelisable subsets}
\label{algo:1}
\SetAlgoLined
\KwIn{Nonempty set of checks $V$ of one type, with supports $S_i$}
\KwOut{A valid partition and its optimality status}
$N\gets |V|$\;
\textbf{Variables:}
$c_i\in\{0,\ldots,N-1\}$ for each $i\in V$,
and $K\in\{1,\ldots,N\}$\;
\textbf{Minimise:} $K$\;
\textbf{Subject to:}\\
\Indp
$c_i<K$ for every $i\in V$\;
$\operatorname{AllDifferent}(\{c_i:q\in S_i\})$
for every data qubit $q$\;
$c_{i_0}=0$ for an arbitrary $i_0\in V$\;
\Indm
Solve the constraint model\;
\eIf{a feasible solution is found}{
    \Return nonempty subsets
    $\mathcal{S}_c=\{i:c_i=c\}$ and solver status\;
}{
    \Return no colouring found within the solver run\;
}
\end{algorithm}

Assigning each check a unique colour is always feasible, while each hyperedge $E_q$ forms a clique in the check-conflict graph, so the largest number $\Delta$ of checks acting on a single data qubit gives a lower bound,
\begin{equation}
    \Delta=\max_q |E_q|\leq \chi_S(H)\leq |V|.
    \label{eq:chi_bounds}
\end{equation}

For hyperbolic surface codes, we need to consider the tiling and compactification of the surface. The results for the $\{5,4\}$ hyperbolic surface codes are listed in \cref{tab:hyp-5-4-colouring}. Every data qubit of these codes is acted on by two checks of each type, so the check-conflict graph has an edge for each data qubit, and $\chi_S=2$ only if this graph contains no odd cycles. Each $X$ check acts on the five edges of a pentagonal face of the tiling, so the $X$ check-conflict graph is the dual $\{4,5\}$ tiling, whose faces have four sides, and $\chi_S(H_X)=2$ unless the compactification introduces an odd cycle around the surface, as for the $[[40,6,4]]$ code. Each $Z$ check acts on the four edges at a vertex, so the $Z$ check-conflict graph is the $\{5,4\}$ tiling itself, whose pentagonal faces are odd cycles, and $\chi_S(H_Z)\geq 3$ for every instance.

\section{Probability distributions of different approaches for HEG trials \label{app. probability}}
In order to maximise the efficiency of our distributed error-corrected architecture, we want to identify an approach to perform HEG trials that achieves a high success probability using the least amount of time. Specifically, let $K$ be the random variable corresponding to the number of elapsed HEG trial slots. We are interested in the cumulative distribution function (CDF) $P(K \leq k)$ for $k \in \mathbb{Z}^+$. Here, we derive analytic expressions for the probabilities of the sequential HEG scheme used in the main text, and compare it with alternative approaches.

\subsection{General scheme and primitive success probabilities}
\begin{table}[tbp]
    \centering
    \renewcommand{\arraystretch}{2}
    \setlength{\tabcolsep}{0.5em}
    \begin{tabular}{ccc|cc}\toprule
         $\boldsymbol{n}$ & $\boldsymbol{k}$ & $\boldsymbol{d}$ & $\boldsymbol{\chi_S(H_X)}$ & $\boldsymbol{\chi_S(H_Z)}$ \\
        \hline
        30 & 5 & 3 & 2 & 4\\
        \hline
        40 & 6 & 4 & 4 & 3\\
        \hline
        160 & 18 & 6 & 2 & 3\\
        \hline
        360 & 38 & 8 & 2 & 3\\
        \hline
        1800 & 182 & 10 & 2 & 3\\
        \botrule
    \end{tabular}
    \caption{Strong chromatic numbers of the $X$- and $Z$-check hypergraphs, that is, the numbers of parallelisable $X$- and $Z$-check subsets, for the $\{5,4\}$ hyperbolic surface code instances considered, obtained with \cref{algo:1}. Checks within each subset have disjoint data-qubit supports.}
    \label{tab:hyp-5-4-colouring}
\end{table}

Measuring a weight-$w$ check requires preparing a $w$-qubit GHZ state. In the fusion method, we need to successfully generate $w-1$ Bell pairs pairwise between $w$ modules to form a linear connection, and for the analysis that follows, let us call each pair of these modules a \textit{slot} for HEG trials. We perform the HEG trials by separating them into parallel layers L1 and L2, where each layer contains $m = \lfloor w/2\rfloor$ slots at each moment per check, and we choose without loss of generality that we always start from L1. Notice that this means that we are attempting to create one more Bell pair than needed for even-weight checks, e.g., when $w = 4$, L1 and L2 both attempt to generate 2 Bell pairs. As discussed in the main text, this freedom, afforded by the ring connectivity, implies that even-weight checks can generally be performed earlier than odd-weight checks.

While more dynamic approaches to the HEG trials can be envisioned, in this work, we restrict our attention to those approaches that keep the parallel layers unchanged throughout the HEG trials. Within these simplified approaches, we identify the sequential and interleaved approaches.

Regardless of the specific implementation, a few probability mass functions (PMFs) and CDFs commonly appear as primitives that the resultant probabilities consist of. Defining $p$ as the success probability of each independent trial and $q = 1 - p$, these are given by:
\begin{itemize}
    \item CDF of succeeding all $m$ slots by trial $t$:\\$G^{(m)}(t) = (1-q^t)^m$
    \item PMF of succeeding all $m$ slots at trial $t$:\\$H^{(m)}(t) = G^{(m)}(t) - G^{(m)}(t-1)$
    \item CDF of succeeding at least $m-1$ out of $m$ slots by trial $t$:\\$I^{(m)}(t) = G^{(m)}(t) + m q^t G^{(m-1)}(t)$
\end{itemize}
The CDF $G^{(m)}(t)$ corresponds to that of $m$ independent geometric random variables. The PMF $H^{(m)}(t)$ is then obtained by the definition of CDFs. The final CDF $I^{(m)}(t)$ adds to $G^{(m)}(t)$ the probability that exactly one of the $m$ slots has not yet succeeded. The following cumulative probabilities will consist of these primitives.

\subsection{\texorpdfstring{$w = 2$}{w = 2} (Single Bell pair)}
Consider a weight-2 check, which only requires the generation of a single Bell pair, i.e., we only need L1 with $m = 1$. Each attempt is an independent Bernoulli trial, so the desired CDF is given by $P(K\leq k) = G^{(1)}(k)$.

\subsection{Odd \texorpdfstring{$w > 2$}{w > 2}}
For the sequential approach, let $T_1$ and $T_2$ denote the
numbers of trial slots required to complete all $m$ slots in L1
and L2, respectively. L2 starts from scratch after L1 completes
and uses independent HEG trials. Hence $T_1$ and $T_2$ are
independent, and the CDF of the total preparation time
$K=T_1+T_2$ is
\begin{equation}\label{eq: seq-odd}
    P(K\leq k) = \sum^{k-1}_{t=1}P(T_1=t)P(T_2\leq k - t),
\end{equation}
where the first factor is for L1, the second factor is for L2, and the sum runs over all possible times $t$ at which L1 completes. In this case, the probability is given by inserting $P(T_1=t) = H^{(m)}(t)$ and $P(T_2\leq k - t) = G^{(m)}(k-t)$.

\subsection{Even \texorpdfstring{$w > 2$}{w > 2}}
For even $w>2$, the two layers offer $2m=w$ candidate links,
of which $w-1$ are required. In sequential v1, L1 runs until all
$m$ slots succeed, and L2 runs until at least $m-1$ slots succeed.
In sequential v2, L1 stops as soon as at least $m-1$ slots have
succeeded. Because several slots can succeed in the same trial
step, L1 can finish with either $m-1$ or $m$ successes. L2 then
requires $m$ or $m-1$ successes, respectively.

For sequential v1, the CDF still follows \Cref{eq: seq-odd}. The first factor is still $P(T_1=t) = H^{(m)}(t)$ as L1 remains unchanged, but the second factor is changed to $P(T_2\leq k - t) = I^{(m)}(k-t)$.

For sequential v2, L1 terminates as soon as at least $m-1$ slots have succeeded. We distinguish two disjoint events at time $T_1$: $A_s$, in which exactly $m-1$ slots have succeeded, and $B_s$, in which all $m$ have succeeded. The completion CDF is
\begin{align}\label{eq: seq-even}
\begin{split}
    P(K\leq k)=\sum_{t=1}^{k-1}
    \bigg[
        P(A_s,T_1=t)G^{(m)}(k-t)
        \\+
        P(B_s,T_1=t)I^{(m)}(k-t)
    \bigg].
\end{split}
\end{align}
In event $A_s$, L2 must complete all its slots; in event $B_s$, it need only complete at least $m-1$. Since L2 trials are independent of L1, the corresponding L2 completion probabilities are $G^{(m)}(k-t)$ and $I^{(m)}(k-t)$, respectively. The joint branch-and-stopping-time probabilities are
\begin{align}
\begin{split}
    P(A_s,T_1=t)
    &=mq^t\!\left[G^{(m-1)}(t)-G^{(m-1)}(t-1)\right],\\
    P(B_s,T_1=t)
    &=H^{(m)}(t)-mpq^{t-1}G^{(m-1)}(t-1).
\end{split}
\end{align}

\subsection{Comparison between different approaches}
\label{subsec:heg_approach_comparison}

We compare the two even-weight sequential constructions above with
two interleaved alternatives. In a sequential approach, trials are
performed exclusively in L1 until its stopping condition is met,
then exclusively in L2. In an interleaved approach, we initially
alternate trial slots between L1 and L2, retaining successful Bell
pairs in both layers. Once either layer meets its stopping
condition, only the other layer continues. Within an active layer,
all remaining unsuccessful slots undergo trials in parallel.

For even $w>2$, the four approaches are defined as follows:
\begin{itemize}
    \item \textbf{Seq.\ v1:} Complete all $m$ slots in L1, then
    continue L2 until at least $m-1$ slots have succeeded.
    This is the first sequential construction above.
    \item \textbf{Seq.\ v2:} Stop L1 as soon as at least $m-1$
    slots have succeeded. If it finishes with exactly $m-1$
    successes, L2 must complete all $m$ slots; if it finishes
    with $m$ successes, L2 needs only $m-1$.
    This is the second sequential construction above and the
    approach used in our main simulations.
    \item \textbf{Int.\ v1:} Alternate layers until either
    completes all $m$ slots, then continue the other layer
    until at least $m-1$ of its slots have succeeded.
    \item \textbf{Int.\ v2:} Alternate layers until either
    reaches at least $m-1$ successes. As in Seq.\ v2, the
    other layer must then reach $m$ or $m-1$ successes,
    depending on whether the first layer obtained $m-1$
    or $m$, respectively.
\end{itemize}
For both interleaved variants, successes already obtained in the
other layer count towards its final target.

\begin{figure}[t]
    \centering
    \includegraphics[width=\columnwidth]
        {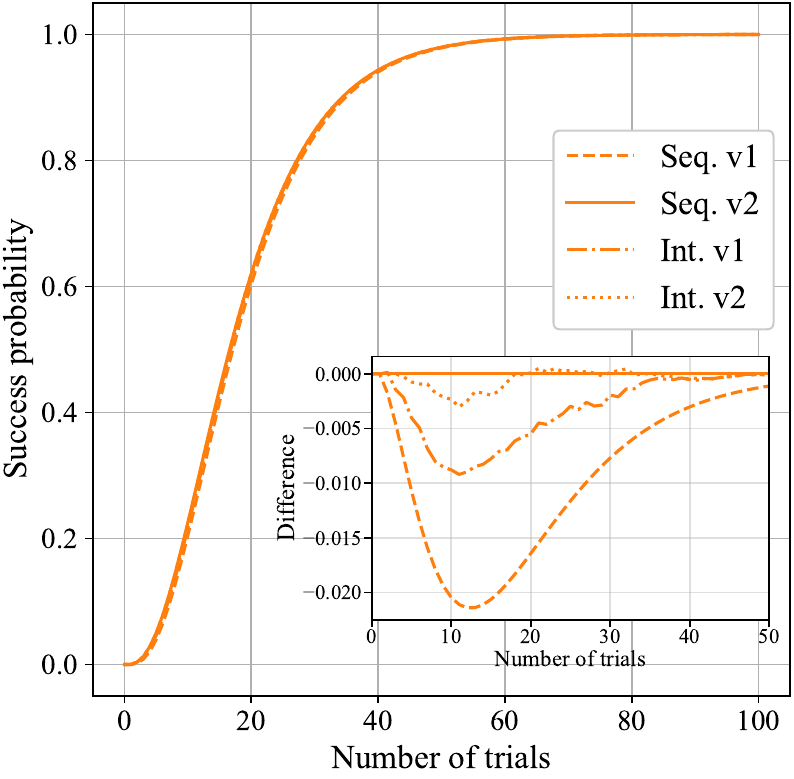}
    \caption{Completion-time CDFs for a weight-$4$ check at
    $p_{\mathrm{trial}}=0.1$. Seq.\ and Int.\ denote the
    sequential and interleaved approaches defined in the text.
    Line styles distinguish the four variants, whose CDFs
    nearly coincide. The inset shows their differences
    $\Delta F_a(k)$ relative to Seq.\ v2 (solid line).
    Sequential CDFs are analytic; interleaved CDFs are
    estimated from $200\,000$ independent samples per approach.}
    \label{fig:heg_approach_comparison}
\end{figure}

\Cref{fig:heg_approach_comparison} compares these approaches for
$w=4$ and $p_{\mathrm{trial}}=0.1$. Writing
$F_a(k)=P(K_a\leq k)$ for approach $a$, the main panel shows
the probability of preparing the required entangled resource
within $k$ HEG trial slots, excluding the subsequent LOCC
measurement buffer. All four CDFs nearly coincide. The inset
resolves their small differences using
\begin{equation}
    \Delta F_a(k)=F_a(k)-F_{\mathrm{Seq.\,v2}}(k),
\end{equation}
where negative values indicate a lower completion probability
than Seq.\ v2. The Seq.\ v2 approach used in this work performs
best among those shown, within the Monte Carlo uncertainty of
the interleaved estimates. Its advantage is modest, however:
Int.\ v2 closely follows it, and even the largest deficit,
for Seq.\ v1, is only approximately two percentage points.
Thus, although the approaches differ in principle, for this example they give very similar
completion-time distributions.

\subsection{Expected measurement yield under a fixed allocation}
\label{app:expected_measurement_yield}

The CDFs above describe the time until the first HEG resource is
ready. To choose a fixed allocation, we instead require the
expected number of \emph{completed measurements} within that
allocation, including repetitions. For check $i$, let $K_{i,j}$
be the HEG preparation time for its $j$th measurement. After each
completion, the check restarts from scratch with independent HEG
trials. The elapsed time to complete $\ell$ measurements is
therefore $\sum_{j=1}^{\ell}(K_{i,j}+k_{\mathrm{buffer}})$.
If $N_i(k)$ counts the measurements completed by elapsed time $k$,
then
\begin{equation}
    \mathbb{E}[N_i(k)]
    =
    \sum_{\ell\geq 1}
    P\!\left(
        \sum_{j=1}^{\ell}
        (K_{i,j}+k_{\mathrm{buffer}})
        \leq k
    \right).
    \label{eq:expected_yield}
\end{equation}
We evaluate this expectation from the first-completion
distribution by a discrete renewal calculation. For a subset
$S$ containing $n_S$ checks, FA selects the smallest integer allocation $k_S$ such that
$\sum_{i\in S}\mathbb{E}[N_i(k_S)]\geq\gamma n_S$.

\section{Effective error model for fused GHZ states}
\label{sec:GHZ error model}

In this work, we consider fusing $n-1$ Bell states to form an
$n$-partite GHZ state used to measure each stabiliser. However, the
fused GHZ state is generally noisy due to errors originating from
various sources.

Denote the identity and Pauli $X$, $Y$, and $Z$ channels applied on
qubit $j$ by $\mathcal{I}_j$, $\mathcal{X}_j$, $\mathcal{Y}_j$, and
$\mathcal{Z}_j$, respectively. We assume that Bell-state preparation
and local CNOT gates are immediately followed by two-qubit
depolarising errors,
\begin{align}
\label{eq: depol_2q}
\mathcal{D}^{(2)}_{i,j}(p)
={}&(1-p)\mathcal{I}_i\mathcal{I}_j
+\frac{p}{15}\bigg(
\mathcal{I}_i\mathcal{X}_j
+\mathcal{I}_i\mathcal{Y}_j
+\mathcal{I}_i\mathcal{Z}_j
\nonumber\\
&+\mathcal{X}_i\mathcal{I}_j
+\mathcal{X}_i\mathcal{X}_j
+\mathcal{X}_i\mathcal{Y}_j
+\mathcal{X}_i\mathcal{Z}_j
\nonumber\\
&+\mathcal{Y}_i\mathcal{I}_j
+\mathcal{Y}_i\mathcal{X}_j
+\mathcal{Y}_i\mathcal{Y}_j
+\mathcal{Y}_i\mathcal{Z}_j
\nonumber\\
&+\mathcal{Z}_i\mathcal{I}_j
+\mathcal{Z}_i\mathcal{X}_j
+\mathcal{Z}_i\mathcal{Y}_j
+\mathcal{Z}_i\mathcal{Z}_j
\bigg).
\end{align}
For use in expressing the effective Bell-pair noise, we also define
the single-qubit depolarising channel
\begin{equation}
\label{eq: depol_1q}
\mathcal{D}^{(1)}_j(p)
=(1-p)\mathcal{I}_j
+\frac{p}{3}
\left(
\mathcal{X}_j+\mathcal{Y}_j+\mathcal{Z}_j
\right).
\end{equation}
Measurement outcomes are subject to independent bit-flip
errors, represented by
\begin{equation}
\label{eq: bitflip_1q}
\mathcal{B}^{(1)}_j(p)
=(1-p)\mathcal{I}_j+p\mathcal{X}_j
\end{equation}
immediately before a $Z$-basis measurement. Faults at distinct
physical locations are assumed independent.

Here, we derive an equivalent error model in which
Bell-pair, fusion-CNOT, and fusion-detection errors are propagated
to the end of GHZ state preparation and applied to an otherwise
ideal GHZ state. This effective error model is used in the numerical simulations presented in the main text. We first describe the fusion protocol and then
derive the effective channels associated with each error source.

All channels below act as the identity on qubits not explicitly
specified. Products of channels on disjoint qubits denote their
tensor product. When their supports overlap, composition will be
stated explicitly.

\subsection{Fusion-based GHZ state preparation protocol}

\begin{figure}
    \centering
    \includegraphics[width=0.65\columnwidth]
        {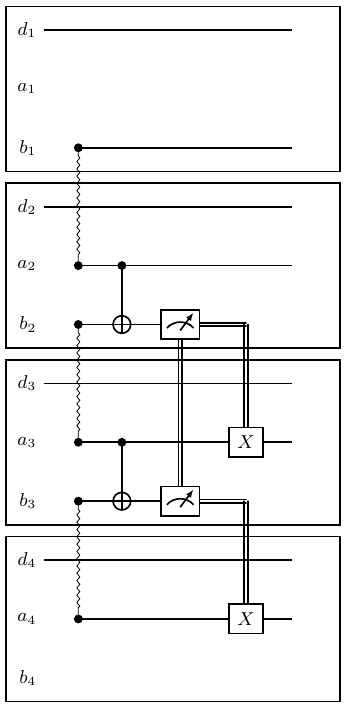}
    \caption{
    Generation of a remote $n$-qubit GHZ state by fusing $n-1$
    successfully prepared Bell states, illustrated for $n=4$.
    Classical processing of the fusion outcomes follows
    \Cref{eq: discrete_diff_def}. The conditional $X$ operations
    represent Pauli-frame corrections and need not be implemented
    as physical gates. Data qubits are shown only to indicate the
    modular layout.
    }
    \label{fig: ghz_circ}
\end{figure}

Consider the Bell state
\[
\ket{\Phi^+}
=\frac{1}{\sqrt{2}}(\ket{00}+\ket{11}).
\]
The quantum circuit shown in \cref{fig: ghz_circ} fuses $n-1$ such
Bell states into the $n$-partite GHZ state
\[
\ket{\mathrm{GHZ}_n}
=\frac{1}{\sqrt{2}}
\left(\ket{00\ldots0}+\ket{11\ldots1}\right).
\]

For the derivation, denote the retained GHZ qubits by
$q_1,\ldots,q_n$ and the measured fusion ancillas by
$c_2,\ldots,c_{n-1}$. The Bell pairs are initially shared between
$q_1$ and $q_2$, and between $c_{j-1}$ and $q_j$ for
$j=3,\ldots,n$. A CNOT is applied from $q_j$ to $c_j$ for each
$j=2,\ldots,n-1$, followed by a $Z$-basis measurement of $c_j$.
These CNOTs act on disjoint pairs of qubits.

The hardware labels in \cref{fig: ghz_circ} are related to this
notation by
\begin{align*}
    q_1&=b_1,\\
q_j&=a_j\quad (j=2,\ldots,n),\\
c_j&=b_j\quad (j=2,\ldots,n-1).
\end{align*}

Intuitively, the CNOT gates followed by $Z$-basis measurements
measure parities between pairs of Bell states. Depending on the
binary measurement outcomes, bit-flip corrections are required to
make the parities pairwise even. Let
$x\in\{0,1\}^{n-2}$ denote the measurement outcomes, with $x_j$
corresponding to the outcome on $c_{j+1}$. The correction indicators
$y\in\{0,1\}^{n-2}$ are determined classically by the recursive
formula~\cite{watts2019exponential}
\begin{equation}
\label{eq: discrete_diff_def}
y_0=0,\qquad
y_j=x_j\oplus y_{j-1},
\qquad j=1,\ldots,n-2.
\end{equation}
The correction on $q_{j+2}$ is $X^{y_j}$. Equivalently,
\[
y_j=\bigoplus_{\ell=1}^{j}x_\ell.
\]
These corrections can be implemented as noiseless Pauli-frame
updates rather than physical $X$ gates. All output states and
effective errors below are expressed relative to this tracked
Pauli frame.

\subsection{Noisy detection}

We begin by considering bit-flip detection errors in the fusion
$Z$-basis measurements. Even a single detection error can produce
a high-weight error through an incorrect Pauli-frame update.

\begin{lemma}
\label{lemma: discrete_diff}
A single bit-flip error on the outcome of measuring $c_j$ leads to
effective bit-flip errors on
$q_{j+1},q_{j+2},\ldots,q_n$,
for any $j\in\{2,\ldots,n-1\}$.
\end{lemma}

\begin{proof}
Suppose outcome bit $x_\ell$ is flipped. Since
\[
y_k=\bigoplus_{m=1}^{k}x_m,
\]
the correction indicators with $k<\ell$ are unchanged, while
$y_\ell,\ldots,y_{n-2}$ are all flipped. Bit $x_\ell$ corresponds
to the measurement on $c_{\ell+1}$, and correction indicator $y_k$
acts on $q_{k+2}$. Thus an incorrect outcome on $c_j$ changes the
corrections on precisely $q_{j+1},\ldots,q_n$.
\end{proof}

The lemma immediately gives the following effective channel.

\begin{corollary}
\label{theorem: ghz_error_meas}
Suppose the fusion measurement on $c_{j-1}$ produces an incorrect
outcome with probability $p$. Its effect on the retained GHZ state
is equivalent to the channel
\begin{equation}
\label{eq: ghz_error_meas}
\mathcal{E}^{\mathrm{Meas}}_{j,\ldots,n}(p)
=(1-p)\bigotimes_{k=j}^{n}\mathcal{I}_{q_k}
+p\bigotimes_{k=j}^{n}\mathcal{X}_{q_k},
\end{equation}
for $j=3,\ldots,n$.
\end{corollary}

\begin{proof}
A bit-flip detection error can be represented by
\Cref{eq: bitflip_1q} immediately before the $Z$-basis measurement.
With probability $1-p$ the recorded outcome is correct. With
probability $p$ it is flipped, producing the suffix of $X$ errors
specified by \Cref{lemma: discrete_diff}.
\end{proof}

\subsection{Noisy local gates}

The conditional $X$ corrections are implemented as noiseless
Pauli-frame updates, so we do not assign physical gate errors to
them. The physical local gates considered in the fusion protocol
are therefore the CNOT gates acting from $q_j$ to $c_j$ for
$j=2,\ldots,n-1$.

The depolarising channel
$\mathcal{D}^{(2)}_{q_j,c_j}(p)$ following each ideal CNOT can affect
both the retained qubit and the measured outcome. An $X$ or $Y$
component on $c_j$ flips its $Z$-basis measurement outcome and
therefore changes the subsequent Pauli-frame corrections.

\begin{lemma}
\label{theorem: ghz_error_gates}
Suppose a fusion CNOT with control $q_j$ and target $c_j$ is
followed by a two-qubit depolarising error of probability $p$.
Its effective channel on the retained GHZ qubits is
\begin{align}
\label{eq: ghz_error_gates}
\mathcal{E}^{\mathrm{CNOT}}_{j,\ldots,n}&(p')
={}(1-p')\bigotimes_{k=j}^{n}\mathcal{I}_{q_k}\\
&+\frac{p'}{7}\bigg(
\mathcal{X}_{q_j}
+\mathcal{Y}_{q_j}
+\mathcal{Z}_{q_j}
+\bigotimes_{k=j+1}^{n}\mathcal{X}_{q_k}
\nonumber\\
&
+\bigotimes_{k=j}^{n}\mathcal{X}_{q_k}
+\mathcal{Y}_{q_j}
 \bigotimes_{k=j+1}^{n}\mathcal{X}_{q_k}
+\mathcal{Z}_{q_j}
 \bigotimes_{k=j+1}^{n}\mathcal{X}_{q_k}
\bigg),\nonumber
\end{align}
where $p'=14p/15$ and $j=2,\ldots,n-1$.
\end{lemma}

\begin{proof}
By \Cref{lemma: discrete_diff}, an $X$ or $Y$ component on the
measured fusion ancilla produces a suffix of erroneous
Pauli-frame corrections. We therefore classify the post-CNOT
Pauli faults according to their action on the retained qubit
and the fusion-measurement outcome.

Write a post-CNOT Pauli fault as $P_{q_j}Q_{c_j}$, with
$P,Q\in\{I,X,Y,Z\}$, and define
\[
S_j=X_{q_{j+1}}\cdots X_{q_n}.
\]
If $Q=I$ or $Z$, the recorded outcome is unchanged and the
effective output error is $P_{q_j}$. A $Z$ on the measured ancilla
contributes only a branch-dependent global phase. If $Q=X$ or
$Y$, the outcome is flipped and the effective error is
$P_{q_j}S_j$, up to an irrelevant global phase.

Among the 15 nonidentity two-qubit Pauli faults,
$I_{q_j}Z_{c_j}$ has no effect on the retained state. The remaining
14 faults form seven pairs with identical effective action:
\[
X_{q_j},\quad
Y_{q_j},\quad
Z_{q_j},\quad
S_j,\quad
X_{q_j}S_j,\quad
Y_{q_j}S_j,\quad
Z_{q_j}S_j.
\]
Each pattern therefore occurs with probability $2p/15$.
The effective identity probability is
\[
1-p+\frac{p}{15}=1-\frac{14p}{15}.
\]
Setting $p'=14p/15$ gives the stated channel.
\end{proof}

\subsection{Noisy Bell pairs}

We assume that each successfully prepared Bell state is followed
by a two-qubit depolarising channel. We now study how these errors
propagate through the fusion operations.

\begin{lemma}
\label{lemma: depols}
Applying a two-qubit depolarising channel of probability $p$ to
$\ket{\Phi^+}$ is equivalent, on this Bell input, to applying a
single-qubit depolarising channel of probability $p'=4p/5$ to
either one of its two qubits.
\end{lemma}

\begin{proof}
Let
\[
\rho_{\Phi^+}=\ket{\Phi^+}\bra{\Phi^+}.
\]
A single-qubit depolarising channel on either endpoint gives
\begin{align}
\mathcal{D}^{(1)}_1(p')(\rho_{\Phi^+})
={}&\mathcal{D}^{(1)}_2(p')(\rho_{\Phi^+})\\
={}&(1-p')\rho_{\Phi^+}
+\frac{p'}{3}\bigg{(}
\ket{\Phi^-}\bra{\Phi^-}\nonumber\\
&+\ket{\Psi^+}\bra{\Psi^+}
+\ket{\Psi^-}\bra{\Psi^-}\bigg{)}\nonumber.
\end{align}
Of the 15 nonidentity two-qubit Paulis, three preserve
$\rho_{\Phi^+}$, while four map it to each of the other three
Bell states. Hence
\begin{align}
\mathcal{D}^{(2)}_{1,2}(p)(\rho_{\Phi^+})
={}&\left(1-p+\frac{3p}{15}\right)\rho_{\Phi^+} +\frac{4p}{15}\bigg{(}
\ket{\Phi^-}\bra{\Phi^-}
\nonumber\\
&+\ket{\Psi^+}\bra{\Psi^+}
+\ket{\Psi^-}\bra{\Psi^-}
\bigg{)}.
\end{align}
This agrees with the single-qubit expression when $p'=4p/5$.
The equivalence concerns the resulting Bell state, rather than
equality of the channels on arbitrary two-qubit inputs.
\end{proof}

The following corollary combines
\Cref{lemma: discrete_diff,lemma: depols}
to obtain an effective model for noisy Bell pairs fused into a
GHZ state.

\begin{corollary}
\label{theorem: ghz_error}
Let $n\geq3$. Suppose each of the $n-1$ Bell pairs used in the
fusion protocol is independently affected by a two-qubit
depolarising channel of probability $p$. The resulting GHZ state
is equivalent to an ideal GHZ state followed by
$\mathcal{D}^{(1)}_{q_1}(p')$,
$\mathcal{D}^{(1)}_{q_n}(p')$, and the channels
\begin{align}
\label{eq: ghz_error_2q}
\mathcal{E}^{\mathrm{Bell}}_{j,\ldots,n}(p')
={}&(1-p')\bigotimes_{k=j}^{n}\mathcal{I}_{q_k}\\
&+\frac{p'}{3}\bigg(
\bigotimes_{k=j}^{n}\mathcal{X}_{q_k}
+\mathcal{Y}_{q_j}
 \bigotimes_{k=j+1}^{n}\mathcal{X}_{q_k}
+\mathcal{Z}_{q_j}
\bigg),\nonumber
\end{align}
for $j=3,\ldots,n-1$, where $p'=4p/5$. These channels are
composed, with one channel for each original Bell pair.
\end{corollary}

\begin{proof}
Using \Cref{lemma: depols}, we replace each Bell-pair depolarising
channel by an equivalent single-qubit depolarising channel,
choosing the endpoint that simplifies its propagation.

For the Bell pair shared between $q_1$ and $q_2$, choose
$\mathcal{D}^{(1)}_{q_1}(p')$. Since $q_1$ participates in no
fusion CNOT, this channel acts directly on the final GHZ state.
For the Bell pair shared between $c_{n-1}$ and $q_n$, choose
$\mathcal{D}^{(1)}_{q_n}(p')$. This also propagates directly to the end. The only subsequent correction on $q_n$ is a Pauli-frame update, and depolarising noise is invariant under Pauli conjugation.

For an interior Bell pair shared between $c_{j-1}$ and $q_j$,
where $j=3,\ldots,n-1$, choose
$\mathcal{D}^{(1)}_{c_{j-1}}(p')$. Propagation through the CNOT
controlled by $q_{j-1}$ and targeting $c_{j-1}$ gives
\begin{align}
\mathcal{E}^{\mathrm{Bell}\,(1)}_{q_{j-1},c_{j-1}}&(p')
={}(1-p')\mathcal{I}_{q_{j-1}}\mathcal{I}_{c_{j-1}}\\
&+\frac{p'}{3}\big(
\mathcal{I}_{q_{j-1}}\mathcal{X}_{c_{j-1}}
+\mathcal{Z}_{q_{j-1}}\mathcal{Y}_{c_{j-1}}
+\mathcal{Z}_{q_{j-1}}\mathcal{Z}_{c_{j-1}}
\big).\nonumber
\end{align}
An $X$ or $Y$ on $c_{j-1}$ flips its measured outcome. Defining
\[
S=X_{q_j}\cdots X_{q_n},
\]
the three nonidentity terms therefore produce the output errors
\[
S,\qquad Z_{q_{j-1}}S,\qquad Z_{q_{j-1}},
\]
respectively.

The ideal GHZ state satisfies
\[
Z_{q_{j-1}}Z_{q_j}\ket{\mathrm{GHZ}_n}
=\ket{\mathrm{GHZ}_n}.
\]
Consequently, the above errors have the same action on the GHZ
state, up to global phases, as
\[
X_{q_j}\cdots X_{q_n},\qquad
Y_{q_j}X_{q_{j+1}}\cdots X_{q_n},\qquad
Z_{q_j}.
\]
This yields \Cref{eq: ghz_error_2q}.

The final replacement uses stabiliser equivalence on the GHZ
state; it is not an equality of the corresponding channels on
arbitrary inputs. Since all other effective faults are Pauli
errors, this equivalence remains valid when the independent
faults are combined.
\end{proof}

For $n=3$, there are no interior Bell-pair channels, so only the
two endpoint channels remain. For $n=2$, the GHZ state is itself
a single Bell pair and no fusion is required. Its effective
Bell-pair noise is therefore
\begin{equation}
\label{eq: ghz_error_bell_n2}
\mathcal{D}^{(1)}_{q_1}(4p/5),
\end{equation}
or equivalently the same channel on $q_2$, but not both.
Applying one channel to each endpoint would count the same
Bell-pair noise twice.
\begin{table*}[t]
    \centering
    \renewcommand{\arraystretch}{2}
    \setlength{\tabcolsep}{0.5em}
    \begin{tabular}{l|l|c|c}\toprule
\textbf{Error type} & \textbf{Implementation} &
\textbf{Probability} & $\boldsymbol{p=10^{-3}}$ \\
\hline
Remote entanglement & Bell-pair depolarising error, propagated into GHZ faults
& $p$ & $10^{-3}$ \\
\hline
Initialisation/reset & Bit flip after data or ancilla reset
& $p/10^{3}$ & $10^{-6}$ \\
\hline
Idling & Single-qubit dephasing per trial slot
& $p/10^{3}$ & $10^{-6}$ \\
\hline
Single-qubit operations & Depolarising faults on modelled basis-change gates
& $p/10^{2}$ & $10^{-5}$ \\
\hline
Two-qubit operations & Depolarising faults on local interactions,
including GHZ-fusion faults
& $p/10$ & $10^{-4}$ \\
\hline
Measurement & Bit flip before ancilla or data readout
& $p/10$ & $10^{-4}$ \\
\botrule
\end{tabular}
    \caption{Noise model for a maximally-modular trapped-ion quantum network. The idling probability is specified per HEG trial slot; the last
column gives the probabilities at $p=10^{-3}$.}
\label{tab:noise model}
\end{table*}
\subsection{Combined preparation-error model}

We now combine the independent preparation faults. Let
$p_{\mathrm B}$, $p_{\mathrm C}$, and $p_{\mathrm M}$ denote
the Bell-pair, fusion-CNOT, and fusion-measurement error
probabilities, respectively, and define
\[
p_{\mathrm B}'=\frac{4p_{\mathrm B}}5,
\qquad
p_{\mathrm C}'=\frac{14p_{\mathrm C}}{15}.
\]

For $n\geq3$, write the total effective Bell-pair channel as
\begin{equation}
\mathcal{E}_{\mathrm B}
=
\mathcal{D}^{(1)}_{q_1}(p_{\mathrm B}')
\circ
\mathcal{D}^{(1)}_{q_n}(p_{\mathrm B}')
\circ
\left(
\prod_{j=3}^{n-1}
\mathcal{E}^{\mathrm{Bell}}_{j,\ldots,n}(p_{\mathrm B}')
\right),
\end{equation}
where products here and below denote channel composition, and
an empty product is the identity channel. For $n=2$, define
instead
\[
\mathcal{E}_{\mathrm B}
=\mathcal{D}^{(1)}_{q_1}(p_{\mathrm B}').
\]

\begin{theorem}
\label{theorem: ghz_error_combined}
Under the independent stochastic Pauli noise assumptions above,
the noisy fusion protocol prepares the state
\begin{equation}
\label{eq: ghz_error_combined}
\rho_{\mathrm{GHZ}}
=
\mathcal{E}_{\mathrm{prep}}
\left(
\ket{\mathrm{GHZ}_n}\bra{\mathrm{GHZ}_n}
\right),
\end{equation}
where
\begin{equation}
\mathcal{E}_{\mathrm{prep}}
=
\left(
\prod_{j=3}^{n}
\mathcal{E}^{\mathrm{Meas}}_{j,\ldots,n}(p_{\mathrm M})
\right)
\circ
\left(
\prod_{j=2}^{n-1}
\mathcal{E}^{\mathrm{CNOT}}_{j,\ldots,n}(p_{\mathrm C}')
\right)
\circ\mathcal{E}_{\mathrm B}.
\end{equation}
\end{theorem}

\begin{proof}
The preceding results propagate each physical fault into a Pauli
error on the retained GHZ qubits. Fusion outcomes enter the
Pauli-frame corrections linearly over binary arithmetic, so the
effects of multiple faults combine by Pauli multiplication.

Each physical fault location is independent, and its effective
channel must therefore be composed with those of the other
locations. Pauli conjugation channels commute, since any
anticommutation introduces only a global phase. The stated
composition consequently reproduces the output-state
distribution, including simultaneous faults.
\end{proof}

The combined model is exact under the stated noise assumptions,
rather than a first-order expansion in the error probabilities.
In particular, composition retains events in which multiple faults
occur and either reinforce or cancel one another. Additional
independent Pauli channels, such as an explicitly specified
idling-dephasing channel, can be composed with this preparation
model.

\section{Details of noise model inspired by trapped-ion quantum networks}
\label{app:noise_model}
Our model (summarised in \cref{tab:noise model}) represents a network of small trapped-ion modules connected by
optical links. Long-lived hyperfine or ground-state-Zeeman qubits provide a motivation for treating
storage errors as predominantly dephasing
\cite{langer2005ionmemory,sepiol2019memory}. Within a module, ions can be
manipulated by single- and two-qubit gates and, where required, transported
between trapping regions \cite{kielpinski2002architecture}. High-fidelity
local operations have been demonstrated over a range of gate durations
\cite{ballance2016gates,schafer2018fast}. These experiments motivate the
hierarchy between storage, local-operation, and readout times in our model,
rather than fixing its parameters to a particular device.

Remote Bell pairs can be heralded by interfering photons emitted from `network' ions
in different modules and detecting the resulting optical signal
\cite{stephenson2020network,krutyanskiy2023network,main2025distributed}. While this is currently the bottleneck of modular quantum devices~\cite{araki2025space}, we consider a relatively high trial success probability of
$p_{\mathrm{trial}}=0.1$ that is expected to be achievable with cavity-enhanced ion--photon interfaces through improved single-photon
extraction efficiency~\cite{schupp2021interface}. If no herald is detected, the network ions are reinitialised and another trial commences; unsuccessful attempts should therefore not produce errors on a data qubit other than through prolonging the schedule and thus
increasing exposure to idling noise.

Successful Bell pairs are used to prepare the GHZ ancillas required for
distributed stabiliser measurements. Creating multipartite entanglement
from remote links has been studied theoretically and experimentally
\cite{debone2020ghz,ainley2024multipartite}. In the circuit simulation, we
first construct the \emph{ideal} GHZ state and then apply an effective
error model for its preparation.

The physical error parameter $p$ sets the depolarising probability of a
successfully prepared Bell pair. The
local two-qubit, single-qubit, measurement, reset, and per-slot
idling error probabilities are respectively
$p/10$, $p/10^{2}$, $p/10$, $p/10^{3}$, and $p/10^{3}$.
Reset and measurement imperfections are represented by bit-flip errors,
while idling is represented by dephasing. For an idle interval of $k$
trial slots, the latter is assigned probability $kp/10^{3}$, using a
linear-in-time approximation. High-fidelity trapped-ion preparation and
readout provide experimental motivation for treating these errors
separately from gate errors \cite{harty2014qubit}. Classical processing and Pauli-frame updates are
assumed noiseless.

One HEG attempt defines a trial slot on the simulated time axis. For the long buffer time, we assign durations
\begin{equation}
(k_{\mathrm{1q}},k_{\mathrm{2q}},k_{\mathrm{meas}},
 k_{\mathrm{shuttle}})=(1,10,100,21)
\end{equation}
to a single-qubit operation, two-qubit operation, measurement, and
shuttling, respectively. The medium and short buffer times divide
each duration by $10$ and $100$, respectively, and take its integer floor.
These give $(0,1,10,2)$ and $(0,0,1,0)$, respectively. The buffer following
a successful HEG trial is
\begin{equation}
k_{\mathrm{buffer}}
=k_{\mathrm{1q}}+2k_{\mathrm{2q}}
 +k_{\mathrm{meas}}+k_{\mathrm{shuttle}}
=
\begin{cases}
142,&\text{Long},\\
14,&\text{Medium},\\
1,&\text{Short}.
\end{cases}
\end{equation}
Note that the short and medium buffer time cases could correspond to an increase in the rate of local operations or, equivalently, unchanged local operations in combination with an increase in remote trial duration and reduction in idling error rate. A check cannot begin another HEG attempt during its LOCC measurement, although other checks in its parallel subset may continue.

\section{Number of completed syndrome-extraction rounds}
\label{app:round_counts}

\begin{table*}[t]
    \centering
    \renewcommand{\arraystretch}{1.25}
    \setlength{\tabcolsep}{0.5em}
    \begin{tabular}{llc|cccc}
        \toprule
        \textbf{Code family} & \textbf{Buffer time}
        & $\boldsymbol{p_{\mathrm{trial}}}$
        & \textbf{FA} & \textbf{YT} & \textbf{GR} & \textbf{CS} \\
        \hline
        Rotated surface code ($d=11$) & Short  & 0.10 & 33.3 & 33.0 & 22.3 & 13.3 \\
        & Medium & 0.10 & 33.1 & 33.0 & 31.8 & 20.7 \\
        & Long   & 0.10 & 33.0 & 33.0 & 33.0 & 33.0 \\
        & Short  & 0.05 & 33.1 & 32.8 & 21.5 & 12.8 \\
        & Medium & 0.05 & 33.0 & 33.0 & 27.3 & 16.8 \\
        & Long   & 0.05 & 33.3 & 33.2 & 34.8 & 33.0 \\
        \hline
        Hyperbolic surface code ($d=8$) & Short  & 0.10 & 24.1 & 24.0 & 17.5 & 10.3 \\
        & Medium & 0.10 & 24.0 & 24.0 & 22.7 & 14.4 \\
        & Long   & 0.10 & 24.0 & 24.0 & 24.0 & 24.0 \\
        & Short  & 0.05 & 24.0 & 24.0 & 17.1 & 10.0 \\
        & Medium & 0.05 & 24.0 & 24.0 & 20.0 & 12.2 \\
        & Long   & 0.05 & 24.4 & 24.4 & 26.4 & 24.0 \\
        \hline
        Bivariate bicycle code ($d=12$) & Short  & 0.10 & 36.2 & 36.0 & 32.7 & 20.5 \\
        & Medium & 0.10 & 36.1 & 36.0 & 39.3 & 26.9 \\
        & Long   & 0.10 & 36.0 & 36.0 & 36.0 & 36.0 \\
        & Short  & 0.05 & 36.1 & 36.0 & 32.3 & 20.1 \\
        & Medium & 0.05 & 36.0 & 36.0 & 36.1 & 23.5 \\
        & Long   & 0.05 & 36.3 & 36.3 & 37.4 & 36.0 \\
        \botrule
    \end{tabular}
    \caption{Mean number of completed syndrome-extraction rounds for each
    case in \cref{fig:multicode_buffer_p_trial}, calculated from 1000 stochastic
    schedules per case. The fixed-allocation (FA), yield-tracking (YT), and gap-responsive (GR) strategies use the target check success rate
    $\gamma=1$; the complete-subset (CS) strategy does not depend on $\gamma$. Short, medium, and long
    denote the three buffer-time regimes.}
    \label{tab:mean_rounds}
\end{table*}

\Cref{tab:mean_rounds} reports the mean number of rounds completed in each case of \cref{fig:multicode_buffer_p_trial}. The schedule stops after the first round
in which the average number of successful measurements per check reaches
$3d$; it does not necessarily run for $3d$ rounds. \Cref{fig:multicode_buffer_p_trial} shows the total circuit duration $T$ and the duration per round $D$, which are related to these counts by $T=D\langle R\rangle$. Some of the differences between the two duration metrics can therefore be understood from the number of rounds.

FA and YT generally complete close to $3d$ rounds at $\gamma=1$. With
short buffers, GR and especially CS often complete fewer rounds because
repeated successes within a subset contribute to the stopping condition.
For long buffers, such repeats are less frequent, and the four strategies
usually complete approximately $3d$ rounds. Some strategies require
slightly more than $3d$ rounds when checks are missed, especially at the
lower trial probability.

These differences explain why the strategies need not be ordered in the same way by $T$ as by $D$. With short buffers, CS has the longest rounds but completes the fewest, and so has the shortest total duration. For the hyperbolic surface code at $p_{\mathrm{trial}}=0.1$, for example, its rounds are about twice as long as those of FA ($D\approx337$ versus $165$ trial slots), but it completes $10.3$ rather than $24.1$ rounds, giving $T\approx3.5\times10^3$ rather than $4.0\times10^3$ trial slots. With long buffers at $p_{\mathrm{trial}}=0.1$, where the strategies complete the same number of rounds, $T$ and $D$ order them in the same way. At $p_{\mathrm{trial}}=0.05$, the additional rounds of GR offset its shorter rounds, so that its total duration is close to that of FA.

\section{Alternative scheduling approaches}
\label{app:alternative_scheduling}

The strategies in the main text are a few of many possible ways to use real-time information. Here, we examine two variations that help to explain our results and suggest directions for future work.

\subsection{Tuning the adjustment strength in YT}
\label{app:ya_strength}

\begin{figure}[!tbp]
    \centering
    \includegraphics[width=\columnwidth]
        {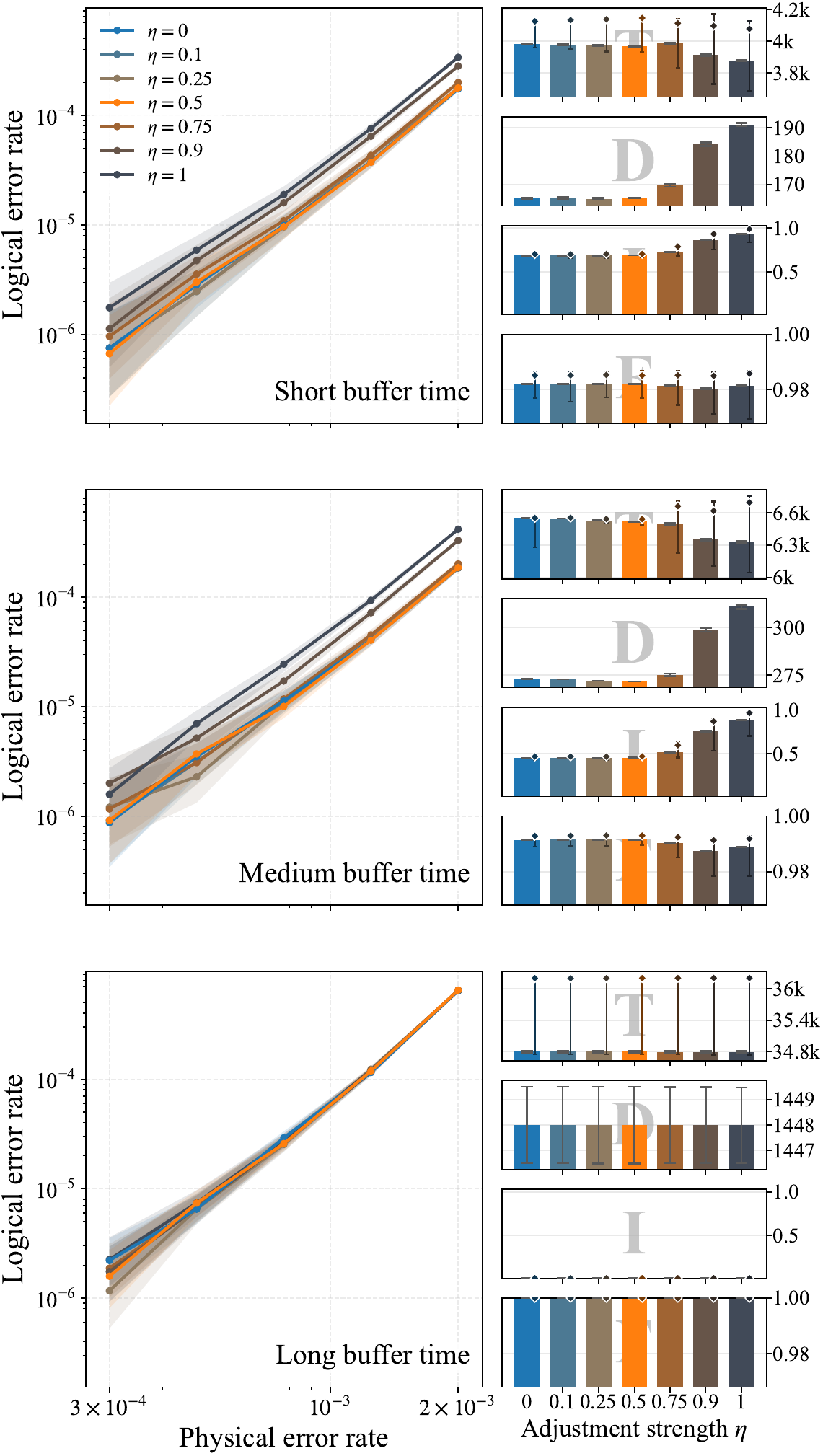}
    \caption{Dependence on the yield-tracking (YT) adjustment strength $\eta$ for
the distance-8 hyperbolic surface code at
$p_{\mathrm{trial}}=0.1$ and $\gamma=1$.
Rows show short, medium, and long buffer times.
Left panels show the capped sum of separately estimated
logical-$X$ and logical-$Z$ whole-circuit block-failure
probabilities, divided by $3d$. Right panels show, from top to bottom, total circuit
duration ($T$), duration per round ($D$), temporal irregularity
($I$), and normalised Jain fairness ($F$). Blue denotes $\eta=0$, equivalent to fixed-allocation (FA), and
orange denotes the main-text choice $\eta=0.5$.
Other colours interpolate between these references and $\eta=1$.
Logical-error shading and metric uncertainty and range markers
follow the conventions of \cref{fig:multicode_buffer_p_trial}.}
    \label{fig:hyp_eta_buffers}
\end{figure}

The adjustment strength $\eta$ controls how strongly YT changes
the baseline allocation in response to the preceding round's yield.
At $\eta=0$, the allocation is unchanged, recovering FA; the main
text uses $\eta=0.5$. \Cref{fig:hyp_eta_buffers} compares different
strengths for the distance-8 hyperbolic surface code with short,
medium, and long buffers.

For the short and medium buffer times, strengths between $\eta=0$ and $0.5$
produce similar logical error rates and schedule metrics.
This explains the close agreement between FA and YT at $\gamma = 1$ in the main text, since the feedback changes the schedules very little over this range. Increasing
$\eta$ beyond $0.5$ does not improve performance in these examples.
Instead, duration per round and temporal irregularity increase,
accompanied by higher logical error rates, while fairness shows
no compensating improvement. Stronger feedback mainly increases fluctuations in the allocation. Feedback based on individual checks or on several previous rounds may therefore be more effective than a stronger response to the previous round alone.

With the long buffer time, all values of $\eta$ give the same schedule metrics and logical error rates within the uncertainty. At $\gamma=1$, the FA allocation is long enough for almost every check to succeed exactly once per round, and only just long enough for a repeated measurement, so repeats are rare. The observed yield therefore equals the target, and YT leaves the allocation unchanged regardless of $\eta$.

\subsection{Disabling repeats in CS}
\label{app:ma_repetitions}

\begin{figure}[!tbp]
    \centering
    \includegraphics[width=\columnwidth]
        {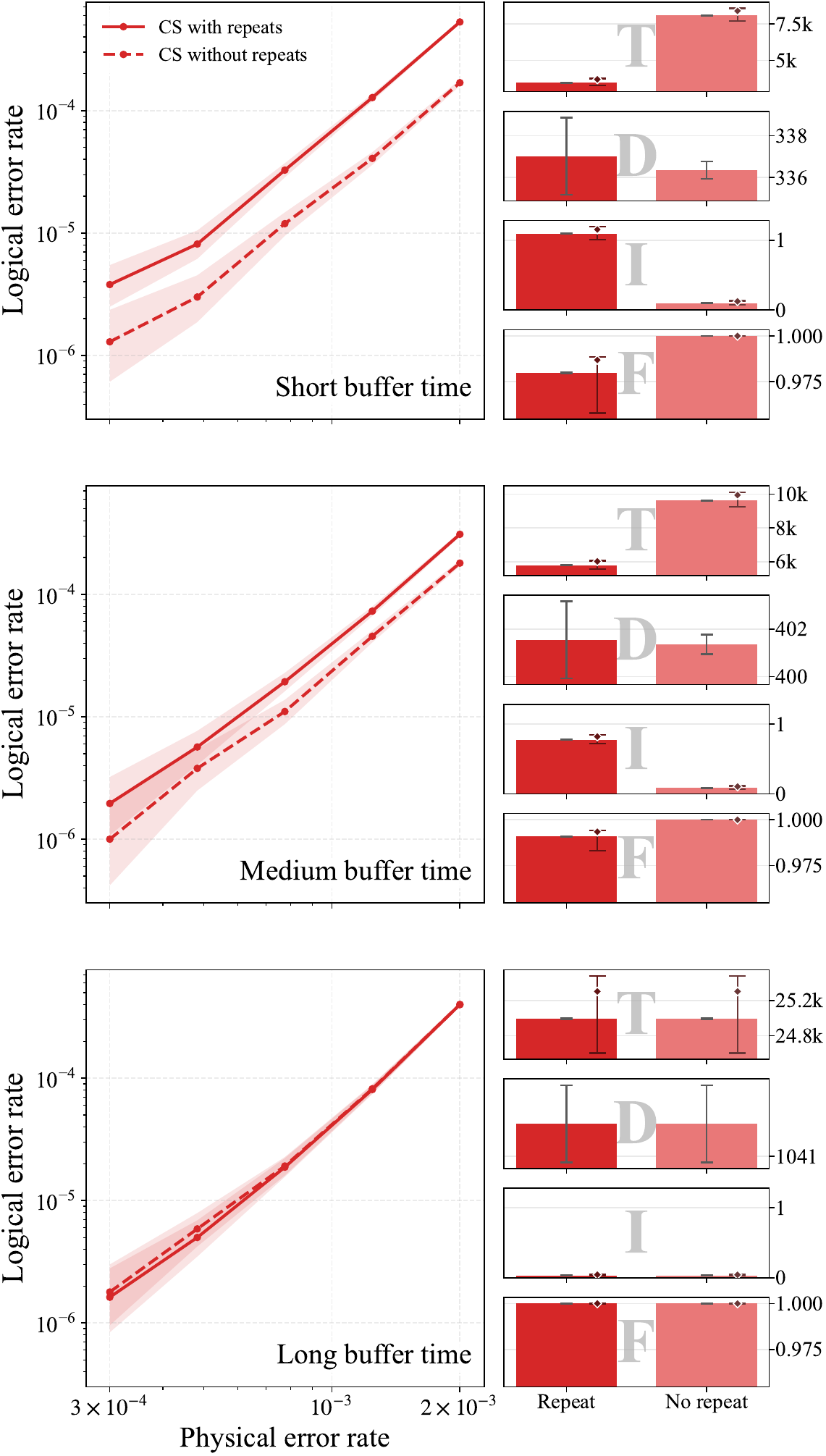}
    \caption{Complete-subset (CS) with and without repeated measurements for the
distance-8 hyperbolic surface code at $p_{\mathrm{trial}}=0.1$.
Rows show short, medium, and long buffer times.
Solid and dashed red curves show results with and without
repeats, respectively. The plotted logical error rate is
the capped sum of separately estimated logical-$X$ and
logical-$Z$ whole-circuit block-failure probabilities, divided
by $3d$. Corresponding metric bars show, from top to bottom, total circuit duration
($T$), duration per round ($D$), temporal irregularity ($I$),
and normalised Jain fairness ($F$). Logical-error shading and metric uncertainty
and range markers follow the conventions of
\cref{fig:multicode_buffer_p_trial}.}
    \label{fig:hyp_ma_repetitions}
\end{figure}

In the main-text CS strategy, checks that succeed early may repeat
while the subset waits for its remaining checks. An alternative
is to stop each check after its first successful measurement,
while retaining the requirement that every check succeeds before
the subset ends. This guarantees exactly one success per check
per round and hence unit Jain fairness.

\Cref{fig:hyp_ma_repetitions} compares these variants for the
distance-8 hyperbolic surface code. Disabling repeats
substantially improves logical performance with short and medium
buffers, despite leaving duration per round almost unchanged.
The temporal irregularity also decreases substantially, because measurements are spread across rounds rather than clustered within a subset. Under our stopping rule, these clustered successes count
towards the average $3d$ target but probe only the short intervals
since the preceding measurements of the same checks.

With a long buffer, repeats are already rare before the
slowest check completes. The two variants therefore have nearly
identical schedule metrics and logical performance. Suppressing repeats therefore helps when measurements are fast compared with HEG, and it would be interesting to test this for the other strategies.

\section{Mechanisms behind the performance of the time-allocation strategies}
\label{app:mechanisms}

Here we explain the results for the $[[144,12,12]]$ BB code in \cref{subsec:simulated_results,subsec:bb_gamma}. Throughout, correlations refer to Spearman rank correlations over the combinations of strategy and $\gamma$ simulated for a given buffer time. 

\subsection{Repeated and missed measurements}
\label{app:mech_repeats}

We begin by defining two quantities to describe how a schedule allocates its measurements. A \emph{repeat} is a second or later success of the same check within one subset, and a \emph{missed} check is one that does not succeed at all in a given round. Let $r$ be the fraction of measurements that are repeats and $m$ be the fraction of checks that are missed per round, averaged over rounds. Each strategy stops once the checks have been measured $3d$ times on average, so these quantities determine the number of rounds $R$. Each round contributes $N(1-m)$ first successes, and these account for a fraction $1-r$ of all $M$ measurements, so that
\begin{equation}
    R=\frac{M}{N}\,\frac{1-r}{1-m},
\end{equation}
which reproduces the simulated number of rounds in every case. A repeat therefore uses up a measurement that would otherwise have taken place in a later round, whereas a missed check is simply retried in the next round and so adds a round.

Repeats are also nearly redundant. The checks in a subset act on disjoint sets of data qubits, so between two measurements of the same check within one subset no other check touches its data qubits, and the second measurement can only detect errors from the short interval in between. This redundancy is a consequence of our fixed, disjoint subsets being scheduled sequentially. If instead subsets were merged or interleaved, for example by measuring $X$ and $Z$ checks that share data qubits in the same subset, such that checks in a subset are no longer disjoint, then other checks would act on a check's data qubits between two of its measurements, and a repeat would carry new syndrome information. We therefore expect repeats to be less costly, and possibly beneficial, for such schedules.

\begin{figure}[!tbp]
\includegraphics[width=\columnwidth]{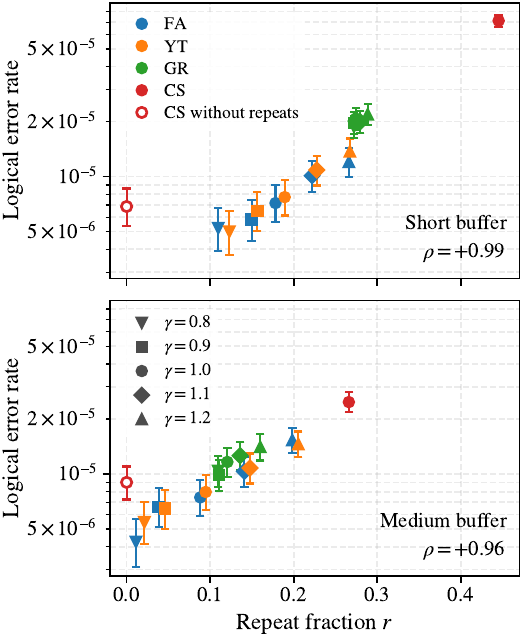}
\caption{Logical error rate of the $[[144,12,12]]$ BB code against the repeat fraction $r$ for the short (top) and medium (bottom) buffer times, at $p_{\mathrm{trial}}=0.1$ and $p=3\times10^{-3}$. Each filled point is one combination of strategy (colour) and $\gamma$ (marker), for the fixed-allocation (FA), yield-tracking (YT), gap-responsive (GR), and complete-subset (CS) strategies; CS is the point with the largest $r$. Open points show CS without repeats. Error bars follow the conventions of \cref{fig:multicode_buffer_p_trial}, and $\rho$ is the Spearman rank correlation over the filled points. The correlations at $p=2\times10^{-3}$ and $4\times10^{-3}$ are similar (\cref{tab:bb_metric_correlations}).}
\label{fig:bb_repeats}
\end{figure}

For the short and medium buffer times, where repeats are common, the logical error rate accordingly rises with the repeat fraction for all four strategies (\cref{fig:bb_repeats}). CS is the extreme case, which waits for the slowest check in each subset to succeed and so gives every other check time to repeat. It therefore completes its measurements in roughly half as many rounds as FA at $\gamma=0.8$. To test whether repeats are the cause of its poor performance, we simulated CS with each check stopped after its first success in a subset, keeping everything else unchanged. This lowers its logical error rate by factors of about ten and three for the short and medium buffer times, respectively, to within factors of about $1.3$ and $2$ of the best FA allocation (\cref{fig:bb_repeats}), suggesting that repeats are the main reason CS performs poorly, particularly for the short buffer time. The hyperbolic surface code shows the same behaviour (\cref{app:ma_repetitions}). The remaining gap is plausibly the cost of waiting for the slowest check in each subset, consistent with its longer rounds (for the short buffer time, $D\approx350$ trial slots, compared with $190$--$210$ for FA at $\gamma=0.8$--$0.9$). The cost of repeats reflects our stopping criterion. In an experiment with a fixed number of rounds, repeats would add measurements rather than displace them.

\subsection{Tolerance to missed checks}
\label{app:mech_missed}

Missed checks do not degrade the logical performance significantly because each subset of the BB code acts on every data qubit exactly once (\cref{subsec:subsets}). A data qubit is left without a check of a given type only if all three of its checks fail, which for independent failures happens with probability $m^3$ per data qubit and round, only $10^{-3}$ even when a tenth of the checks are missed. Moreover, a missed check is postponed rather than lost. For example, with the long buffer time, FA at $\gamma=0.9$ misses about $10\%$ of the checks per round, yet performs as well as CS (\cref{fig:bb_gamma_scan}). In our simulations, the schedules that miss more checks are generally those with shorter allocations, and therefore fewer repeats or less idling, so the additional misses do not increase the logical error rate. An exception is YT at $\gamma=0.8$ for the long buffer time, which misses about a third of the checks per round (\cref{app:mech_gamma}). It therefore needs $56$ rounds rather than $45$ for FA at the same target, and its circuit is about $50\%$ longer, which explains its higher logical error rate in \cref{fig:bb_gamma_scan}. Codes whose data qubits are protected by fewer checks of each type should be less tolerant.

\subsection{Duration per round and temporal irregularity}
\label{app:mech_age}

We now focus on the different metrics and how well they inform the logical error rate for different buffer times (\cref{tab:bb_metric_correlations}). For short and medium buffer times, the temporal irregularity is strongly correlated with the logical error rate and is an effective measure of repeats, since repeats occur in short intervals within a subset, followed by a long gap until the next round. For the long buffer time, idling dominates instead, and almost all logical failures occur in the $X$-basis memory experiment, as expected from the dephasing of idle data qubits. The irregularity is not indicative here, as a schedule in which every check is measured at regular but long intervals has low irregularity, yet leaves the data qubits waiting for a long time.

The duration per round $D$ captures this case instead. For the long buffer time, it is the metric most strongly correlated with the logical error rate. Repeats do not contribute here, as they occur only at the largest values of $\gamma$. Among the ten combinations without any repeats, the logical error rate varies by a factor of about four, and its largest change for FA and GR, between $\gamma=0.9$ and $1.0$, coincides with an increase of about $60\%$ in $D$ (\cref{fig:bb_gamma_scan}). Also, fairness is not indicative of the logical error rate for any buffer time, since every strategy distributes measurements almost evenly across checks. The metric that best indicates the logical error rate therefore depends on the buffer time, so no single metric predicts the strategy ordering in every regime. For the long buffer time, almost all logical failures come from dephasing of idle data qubits, so the noise is strongly biased, and codes tailored to biased noise~\cite{tuckett2018ultrahigh,bonillaataides2021xzzx,roffe2023bias} may reduce the idling penalty further.

\begin{table}[t]
\centering
\small
\renewcommand{\arraystretch}{1.3}
\setlength{\tabcolsep}{0.3em}
\begin{tabular}{l|ccc}\toprule
\textbf{Metric} & \textbf{Short} & \textbf{Medium} & \textbf{Long} \\
\hline
$I$ & $0.88$ to $0.95$ & $0.84$ to $0.90$ & $0.33$ to $0.45$ \\
$r$ & $0.92$ to $0.99$ & $0.91$ to $0.96$ & $0.74$ to $0.84^{\dagger}$ \\
$m$ & $-0.50$ to $-0.38$ & $-0.58$ to $-0.43$ & $-0.48$ to $-0.29$ \\
$D$ & $0.60$ to $0.77$ & $0.62$ to $0.75$ & $0.78$ to $0.87$ \\
$F$ & $0.09$ to $0.23$ & $-0.30$ to $-0.16$ & $-0.17$ to $-0.01$ \\
\botrule
\end{tabular}
\caption{Spearman rank correlation between the logical error rate of the $[[144,12,12]]$ BB code and the temporal irregularity $I$, repeat fraction $r$, missed fraction $m$, duration per round $D$ and normalised Jain fairness $F$, over the $16$ combinations of strategy and $\gamma$ for each buffer time. Ranges are over $p\in\{0.002,0.003,0.004\}$. $^{\dagger}$For the long buffer time, $10$ of the $16$ combinations have no repeats; this correlation reflects the longer allocations of the remaining six rather than an effect of repeats.}
\label{tab:bb_metric_correlations}
\end{table}

\subsection{Dependence on the target check success rate}
\label{app:mech_gamma}

As described in \cref{subsec:bb_gamma}, for the long buffer time the FA allocation grows by more than half between $\gamma=0.9$ and $1.0$ (\cref{fig:bb_gamma_scan}(b)), while the few checks that were previously missed now succeed and almost all of the additional time is spent idling. For the short and medium buffer times there is no such step. The allocation grows smoothly with $\gamma$, and longer allocations incur a cost through additional repeats rather than idling, consistent with the rise in temporal irregularity at large $\gamma$ for the hyperbolic surface code (\cref{fig:hyp_wide_gamma}).

The same interaction affects YT, which rescales the whole allocation even though only its part beyond $k_{\mathrm{buffer}}$ can be used for HEG trials. For the long buffer time at $\gamma=0.8$, its allocation therefore alternates between too short and too long from round to round, and it misses about a third of the checks per round. For the short buffer time, reducing $\gamma$ below $0.8$ brings no further improvement for FA and YT, whose logical error rates at $\gamma=0.5$--$0.7$ (not shown) are within about $15\%$ of those at $\gamma=0.8$ and consistent with them within the uncertainties, whereas GR becomes worse by $10$--$30\%$, presumably because more checks then fail and its subsets are extended more often, giving the other checks more time to repeat. The hyperbolic surface code shows similar behaviour at low targets (\cref{fig:hyp_wide_gamma}).

\subsection{Implications for time-allocation strategies}
\label{app:mech_rule}

Rather than identifying a single optimal strategy, these results point to general principles for allocating time. Our results suggest that when the buffer time is short, a strategy should avoid repeated measurements, and that when it is long, it should avoid leaving the data qubits idle once a subset is complete. In both cases, occasional missed checks may be an acceptable trade-off for bounding the duration of each subset.

For the long buffer time, CS and FA at $\gamma=0.9$ already follow these principles and perform similarly (\cref{fig:bb_gamma_scan}). For the short and medium buffer times, CS without repeats performs within factors of about $1.3$ and $2$ of the best FA allocation, respectively, and whether suppressing repeats also improves the allocation-based strategies remains to be tested (\cref{app:ma_repetitions}). Further gains may instead come from other levels of the framework, for example by overlapping the HEG trials for the next subset with the readout of the previous one, or by scheduling checks without fixed subsets.

\section{Simulation and decoding methods}
\label{app:simulation_methods}

This appendix describes the generation of stochastic schedules,
their conversion into noisy memory experiments, and the decoding
and statistical conventions used in the numerical results.
The physical noise model is specified in
\cref{app:noise_model,sec:GHZ error model}.

\subsection{Stochastic schedule generation}

For each choice of code, scheduling strategy, HEG success
probability, target check success rate, and buffer time, we generate
$1000$ stochastic schedules. HEG trials are independent
between attempts and links, with success probability
$p_{\mathrm{trial}}$. Resource-preparation times follow the
sequential v2 approach of \cref{app. probability}. Following a
successful resource preparation, the check undergoes deterministic
LOCC operations for the prescribed buffer duration. No further
HEG trials for that check occur during this buffer, although
other checks in the subset may continue.

The parallel subsets are fixed before schedule generation.
Within each round, all $X$-check subsets are executed before
the $Z$-check subsets, with a fixed ordering within each type.
The time-allocation strategy determines the duration of each
subset. Unless explicitly disabled in the CS comparison, checks
may succeed repeatedly within a subset. Incomplete entangled
resources are not carried between subset executions.
For a bounded allocation, only measurements that fit within the
allocated duration are retained.

Let $n_i^{(r)}$ be the cumulative number of successful
measurements of check $i$ through round $r$, and let $N$ be the
number of checks. The schedule ends at
\begin{equation}
    R=\min\left\{
        r:\frac{1}{N}\sum_{i=1}^{N}n_i^{(r)}\geq3d
    \right\}.
\end{equation}
The final round is completed in full, so the target can be
exceeded. Subsets and rounds containing no successful checks
still consume their allocated time.

The scheduling decisions use only heralding outcomes and measurement
counts. Consequently, schedules can be generated and saved
independently of the physical error parameter $p$, then reused
across the physical-error-rate scan. This separates variation
in the schedule from the noisy shots sampled for that schedule.

\subsection{Memory circuits and detection events}

For each saved schedule, we construct separate $X$- and $Z$-basis
memory experiments using Stim~\cite{gidney2021stim}. Data qubits
are initially prepared in the corresponding product basis.
The scheduled stabiliser measurements project and monitor the
code, and final destructive data measurements provide the
logical readout.

Each successful check is represented by an ideal GHZ preparation,
the effective preparation-error channels derived in
\cref{sec:GHZ error model}, local data--ancilla interactions,
and ancilla measurement and reset. The gates used solely to
synthesise the ideal GHZ state are not separately assigned
physical gate faults, as those faults are represented by the
effective preparation model. The data-basis Hadamards at the
start and end of an $X$-basis memory experiment likewise have
no separate depolarising channel; preparation and readout are
described by the assigned effective state preparation and measurement (SPAM) channels.

Elapsed waiting times are reconstructed from the schedule and
converted into idling errors, including waits across unsuccessful
subsets and completely empty rounds. The linear-in-time
dephasing approximation and operation durations are those of
\cref{app:noise_model}.

For checks of the selected memory basis, a detection event is
formed from the parity difference between successive successful
measurements of the same check. A skipped measurement introduces no artificial syndrome value. Instead, the next successful measurement is compared with the previous available one, spanning the intervening wait. The first outcome is compared with the known
initial parity, and the last is connected to the corresponding
parity of the final data readout. Checks never measured
successfully are handled through their final data parity and
the initial boundary condition. A schedule-specific detector
error model is therefore constructed for each circuit.

\subsection{Decoding and detector-model approximations}

The rotated and hyperbolic surface codes are decoded using
minimum-weight perfect matching with
PyMatching~\cite{higgott2025sparse}. Stim constructs a detector
error model with graphlike decomposition enabled,
\texttt{decompose\_errors=True}, together with
\texttt{approximate\_disjoint\_errors=True}. Detection events and
logical-observable flips are sampled directly from the noisy
Stim circuit. Thus the circuit samples retain their specified
correlated Pauli faults, while the decoder uses their graphlike
representation.

The BB code is decoded using belief propagation with
ordered-statistics decoding (BP--OSD) from the LDPC
library~\cite{roffe2022ldpc,roffe2020decoding}. Its detector model
is constructed without requesting graphlike decomposition.
Undecomposed hyperedges are retained when forming the binary
detector matrix $H$, logical-observable matrix $O$, and fault
priors. The implementation uses min-sum BP with at most
$10\,000$ iterations, \texttt{ms\_scaling\_factor=0}, and
combination-sweep OSD, \texttt{osd\_method=osd\_cs}, of order $7$.
The decoder estimates a fault vector $\widehat{\boldsymbol e}$;
a shot fails if
\begin{equation}
    O\widehat{\boldsymbol e}
    \neq \boldsymbol\ell
    \pmod 2,
\end{equation}
where $\boldsymbol\ell$ is the sampled logical-observable-flip
vector.

Our error model includes \texttt{CORRELATED\_ERROR} followed by
\texttt{ELSE\_CORRELATED\_ERROR}.
The approximation treats the corresponding disjoint mechanisms
as independent, permitting combinations absent from the
original channel. It is therefore not generally exact, although
the discrepancy is higher order in small branch probabilities.

For the surface codes, this approximation enters the decoding
model but not the circuit sampling. For the BB code,
detection events and logical flips are sampled
from the approximate detector error model itself. The BB results
therefore include this additional sampling approximation,
rather than sampling the original circuit channels exactly.

\subsection{Sampling and logical-failure estimates}

Most circuits are sampled for $1000$ shots, giving
$Q=10^6$ shots for each physical-error-rate point and memory
basis. The BB code at $p = 4 \times 10^{-3}$ uses $100$ shots per circuit, giving $Q=10^5$.

A shot is counted as a logical failure if at least one
decoded logical observable differs from its sampled value.
For codes encoding multiple logical qubits, this is therefore
a code-block failure criterion, not a failure probability
per encoded logical qubit. For memory basis
$\mu\in\{X,Z\}$, the pooled estimate is
\begin{equation}
    \widehat P_\mu
    =\frac{E_\mu}{Q},
\end{equation}
where $E_\mu$ is the number of failed shots.

The combined logical-error plots use
\begin{equation}
\widehat P_{\mathrm{sum}}
=\min(1,\widehat P_X+\widehat P_Z),
\qquad
L=\frac{\widehat P_{\mathrm{sum}}}{3d}.
\end{equation}
The numerator is a proxy constructed from separate memory
experiments, not a jointly sampled probability of an
$X$-or-$Z$ failure. The fixed denominator $3d$ is the nominal
average number of successful measurements requested per check.
The schedule completes its final round in full and can
therefore exceed that target. Accordingly, $L$ is a normalised
whole-experiment failure estimate, rather than an exact
failure probability per round or per successful measurement.

\subsection{Uncertainty conventions}

The logical-error bands use the binomial-likelihood bounds
returned by \texttt{sinter.fit\_binomial}, with
\texttt{max\_likelihood\_factor=1000}. For an effective error
count $E$ among $Q$ shots, the bounds correspond to the
likelihood-ratio region
\begin{equation}
    \mathcal L(\theta)
    \geq
    \frac{\mathcal L(E/Q)}{1000},
    \qquad
    \mathcal L(\theta)
    \propto\theta^E(1-\theta)^{Q-E}.
\end{equation}
For the combined plots, the effective count is
$E=\min(E_X+E_Z,Q)$, with $Q$ the common number of shots.
The resulting bounds are divided by $3 d$.

Schedule metrics are calculated once per schedule.
Their mean intervals use the saved sample standard deviations
and sample counts, with the normal approximation
$\overline x\pm1.96s_x/\sqrt{M_x}$, where $M_x$ is the number
of valid schedule samples for that metric. The displayed
minima, maxima, and $99$th percentiles describe the observed
schedule distribution, rather than uncertainty in its mean.

Duration per round is calculated as a ratio of cohort means,
rather than the mean of the individual schedule ratios.
Its approximate interval combines separate $97.5\%$
normal-approximation intervals for mean duration and mean
round count, using the lower duration bound divided by the
upper round bound, and vice versa. This Bonferroni construction
does not assume independence between duration and round count,
but retains the normal-approximation assumption.

\clearpage

\bibliography{references}

\end{document}